\documentclass{aastex701}
\usepackage{amsmath,amssymb,mathtools,bm,booktabs,array}
\usepackage{algpseudocode}
\newcounter{algo}\renewcommand{\thealgo}{1}
\newcommand{\Tdisc}{T_{\rm disk}}
\newcommand{\Mcore}{M_{\rm core}}
\newcommand{\Rcore}{R_{\rm core}}
\newcommand{\Matm}{M_{\rm atm}}
\newcommand{\rrcb}{r_{\rm RCB}}
\newcommand{\dd}{\mathrm{d}}
\newcommand{\nad}{\nabla_{\rm ad}}
\shorttitle{Unified Atmospheric Retention Criterion}
\shortauthors{Niraj K. Inamdar}
\journalinfo{}
\begin{document}
\title{A Unified Thermodynamic Criterion for Super-Earth and Mini-Neptune Atmospheric Retention}
\author{Niraj K. Inamdar}
\email[show]{nki@alum.mit.edu}
\noaffiliation
\makeatletter\gdef\affil@i{}\makeatother

\begin{abstract}
When a protoplanetary disk disperses, a planet's H/He envelope loses its confining pressure. Whether the envelope is then lost depends on whether the gas is bound, whether enough energy is available to unbind it, and whether it can escape in the time available. We write all three in terms of the Bernoulli number $\mathcal{B}=c_pT-GM_p/r$, which is constant along a hydrostatic adiabat. Gas is lost only if the core's heat can make $\mathcal{B}$ positive and the Parker-type outflow can empty the envelope before the planet cools. The two conditions meet at a heating parameter $\mathcal{H}^\ast=\nabla_{\rm ad}\Lambda-1$, with $\Lambda=\ln(t_w/t_{B0})$ the rate-limit exponent for a window $t_w$. For a $5\,M_\oplus$ planet at $1000$~K, $\mathcal{H}^\ast\approx8.7$ at $t_w=1$~Gyr, the energy condition gives an upper bound $M_{\rm atm}/M_{\rm core}\lesssim7\%$ for loss at the rate limit (full release of the core's heat), in the range separating mini-Neptunes from super-Earths, and the rate condition places the end of loss at $R_B/r_{\rm RCB}\approx28$ for $t_w$ of order $10$~Myr, consistent with published core-powered mass-loss models. Adding an energy budget and an accretion phase gives one time-dependent model from accretion through disk dispersal to late times, whose energy and rate limits take the form of those of earlier work. Integrating the energy budget along the contraction path reduces the retained fraction to an analytic sequence of limits, an energy-conserving stage followed by a rate-limited stage, which reproduces the numerical integration in more than $99.9\%$ of starting states for $1$--$8\,M_\oplus$ at $1000$~K. The model yields the retained fraction over core mass and period, with a transition whose radius slope is close to the observed $-0.09^{+0.02}_{-0.04}$.
\end{abstract}

\section{Introduction}
Super-Earths and mini-Neptunes accrete H/He envelopes while the gas disk is present. When the disk disperses, the envelope loses its outer pressure boundary, and a large fraction of it can be lost \citep{IH12,OW16,GSS16,RO24}. Two limits on that loss are standard. The energy limit requires the luminosity of the cooling envelope and core to supply the binding energy \citep{GSS16,GSS18,GS19}. The rate limit arises because the outflow is a Parker-type wind whose mass flux is suppressed by $\exp(-R_B/\rrcb)$ \citep{OW16,GSS16,BS19}, where $R_B$ is the Bondi radius and $\rrcb$ is the radiative-convective boundary (RCB). \citet{MS21} combine them as a mass-loss rate $\dot M_{\rm atm}=\min(\dot M_L,\dot M_B)$, with $\dot M_L$ the luminosity-limited rate and $\dot M_B$ the Parker-wind rate. \citet{BR19} give a separate sign test, the Bernoulli number, for whether gas in an isothermal envelope is bound, and \citet{TFM24} use the Bernoulli constant of an adiabatic envelope for the energy cost of removing mass.

Here we propose using the Bernoulli number $\mathcal{B}$ as an integrated retention criterion that connects the energy limit to the quantity that sets whether gas is bound. It provides the binding test, the energy per unit mass the heat source must supply, and a regime map in two variables. The energy and rate limits of \citet{GSS16,GSS18}, \citet{GS19}, and \citet{MS21}, and the isothermal-wind loss of \citet{OW16} and \citet{IH12}, appear as special cases (Sec.~\ref{sec:limits}). Integrating the same energy budget along the contraction path of the retreating RCB yields an analytic sequence of an energy-limited and a rate-limited stage that gives the retained fraction $\chi=X_{\rm ret}/X_0$, the envelope mass fraction at $3$~Gyr divided by its value at the onset of dispersal (Algorithm~\ref{alg:chain}, Sec.~\ref{sec:chain}). Related numerical work includes \citet{RO24}, who follow accretion, dispersal, and boil-off with a stellar-evolution code, and \citet{MSSO25}, who replace the Parker rate with hydrodynamic rates; \citet{TFM24}, \citet{OS24}, and \citet{MK26} address early boil-off, the photoevaporation boundary, and giant impacts. Table~\ref{tab:prior} summarizes this work.

The rest of the paper is organized as follows. Section~\ref{sec:rule} defines the Bernoulli number and the retention criterion, and Sec.~\ref{sec:results} applies the criterion statically to the rate and energy limits, the envelope-mass map, and the radius valley. Section~\ref{sec:evol} builds one analytic time-dependent model of a planet from accretion through disk dispersal to $3$~Gyr, with the disk density history $S(t)$ as input, and develops the analytic retention calculation. Section~\ref{sec:limits} relates the model to earlier limits, Sec.~\ref{sec:phasesec} gives the retained fraction over core mass and period and the range of validity, and Sec.~\ref{sec:disk} concludes.

\begin{table*}[!t]
\centering
\caption{Components of retention criteria in the literature. ``Partial'' indicates a restricted form of the criterion. ``Rate limit'' includes Bondi-flux forms with the same exponential \citep{GSS16,GSS18,BS19}. Entries reflect our reading of each paper; \citet{BS19} treat giant impacts after the disk has dispersed.}
\label{tab:prior}
\begin{tabular}{lcccc}
\hline\hline
Paper & Bound test, $\mathcal{B}<0$ & Rate limit & Core-heat budget & Disk timescale \\
\hline
\citet{IH12} & No & No & Yes & Yes \\
\citet{OW16} & No & Yes & Partial & No \\
\citet{GSS16} & No & Yes & Yes & Partial \\
\citet{GSS18} & No & Yes & Yes & No \\
\citet{BS19} & No & Yes & Yes & No \\
\citet{GS19} & No & Yes & Yes & No \\
\citet{BR19} & Isothermal only & No & No & No \\
\citet{MS21} & No & Yes & Yes & Assumed $\tau\ll t_{\rm cool}$ \\
\citet{TFM24} & Cost only & Yes & Partial & No \\
\citet{RO24} & No & Yes & Yes & Yes \\
This work & Adiabatic & Yes & Yes & Yes \\
\hline
\end{tabular}
\end{table*}

\section{Bernoulli Number and Retention Criterion}\label{sec:setup}\label{sec:rule}
\begin{figure}
\centering
\includegraphics[width=0.58\textwidth]{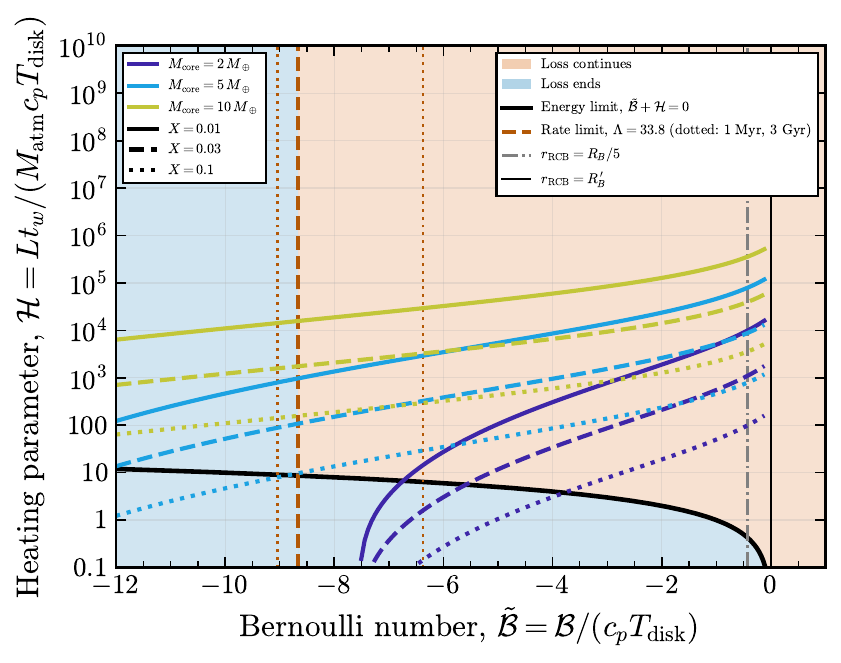}
\caption{Regime map in the Bernoulli number $\tilde{\mathcal{B}}$ and heating parameter $\mathcal{H}$ for $r_H\to\infty$. Loss continues (orange) only where the energy limit (black line) and the rate limit (dark orange dashed line) are both satisfied, and ends (blue) below the energy limit or left of the rate limit. Gray line: $\mathcal{B}=0$ at $R_B/5$ in the simulations of \citet{BR19}. Each curve follows a planet with $T_{\rm disk}=1000$~K and $t_w=1$~Gyr as the RCB radius varies, for $M_{\rm core}=2$, $5$, and $10\,M_\oplus$ (color) and $X=0.01$, $0.03$, and $0.1$ (solid, dashed, dotted). The rate limit is for $\Lambda=33.8$; dotted lines show $t_w=1$~Myr ($\Lambda=25.8$) and $3$~Gyr ($\Lambda=35.1$).}
\label{fig:tracks}
\end{figure}

A planet of mass $M_p=\Mcore+\Matm$ with a core of radius $\Rcore$ sits in disk gas of temperature $\Tdisc$ that obeys the ideal-gas law $P=\rho\mathcal R T$, with $\mathcal R$ the specific gas constant, adiabatic index $\gamma$, $\nad=(\gamma-1)/\gamma$, and $c_p=\mathcal R/\nad$. We use $R_B=GM_p/(\mathcal R\Tdisc)$ for the Bondi radius, with no factor of two and $M_p\simeq\Mcore$ because the envelope's self-gravity is neglected, and $R_B'=\nad R_B$ \citep{GSS16}. The envelope has an adiabat below the RCB at $\rrcb$ and an isothermal layer above it. Hydrostatic equilibrium with $\dd P/\rho=c_p\,\dd T$ gives
\begin{align}
\mathcal{B}&\equiv c_pT-\frac{GM_p}{r}=\text{const.},\nonumber\\
T(r)&=\Tdisc\Big[1+R_B'\Big(\frac1r-\frac1{\rrcb}\Big)\Big],
\label{eq:adiabat}
\end{align}
where the second form agrees with Eqs.~5--6 of \citet{GSS16}. The Bernoulli number is classical \citep{LL87}; \citet{BR19} use it in isothermal form, and \citet{TFM24} show that removing mass $\Delta M$ from an adiabatic envelope costs $\mathcal{B}\,\Delta M$. At the RCB, where $T=\Tdisc$, and including the tidal barrier at the Hill radius $r_H=a\,(M_p/3M_\ast)^{1/3}$, with $a$ the semimajor axis and $M_\ast$ the stellar mass (potential $-\tfrac32GM_p/r_H$; \citealt{BR19}),
\begin{equation}
\tilde{\mathcal{B}}\equiv\frac{\mathcal{B}}{c_p\Tdisc}=1-\frac{R_B'}{\rrcb}+\frac32\frac{R_B'}{r_H}.
\label{eq:Bt}
\end{equation}
Gas that is bound at zero confinement has $\tilde{\mathcal{B}}<0$. We take $r_H\to\infty$ in Figs.~\ref{fig:tracks} and \ref{fig:X}. The evolutions of Sec.~\ref{sec:evol} use $R_{\rm out}=\min(R_B,r_H)$ and omit the Hill term in $\mathcal{B}$. For the fiducial planet at $T_{\rm eq}=1000$~K ($a\approx0.08$~AU, $r_H\approx21R_{\rm core}$) the term would shift $\tilde{\mathcal{B}}$ by $+1.2$; Appendix~\ref{app:hill} shows that including it changes the retained fraction by only a few percent for $M_{\rm core}\le5\,M_\oplus$, that capping the sonic radius at $r_H$ lowers it by at most $22\%$ there, and that neither changes the slope of the transition. The marginal case $\tilde{\mathcal{B}}=0$ is $\rrcb=R_B'$, where the disk-anchored envelopes of \citet{IS15} and \citet{MS21} start. The envelope mass, with $\rho_{\rm RCB}$ the density at the RCB, and the luminosity through the isothermal layer are
\begin{align}
\Matm&=4\pi\rho_{\mathrm{RCB}}\!\int_{\Rcore}^{\rrcb}\! r^2\Big[1+R_B'\Big(\tfrac1r-\tfrac1{\rrcb}\Big)\Big]^{\frac1{\gamma-1}}\,\dd r,\nonumber\\
X&\equiv\frac{\Matm}{\Mcore},
\label{eq:mass}
\end{align}
\begin{equation}
L=\frac{64\pi\sigma\Tdisc^4R_B'}{3\kappa\rho_{\mathrm{RCB}}}
\label{eq:L}
\end{equation}
\citep{GSS16,GSS18}, with Eq.~(\ref{eq:L}) following from radiative diffusion with constant opacity $\kappa$ \citep{KWW12}, where $\sigma$ is the Stefan--Boltzmann constant. Dividing Eq.~(\ref{eq:mass}) by $\Mcore$ fixes $\rho_{\mathrm{RCB}}$ for a given $(\tilde{\mathcal{B}},X)$.

When the disk disperses, the outward pressure gradient at the outer boundary expels gas, and more of it when the heat of the cooling core is included \citep{IH12}.

The window $t_w$ is the time the outflow has to act: the cooling and contraction time of the envelope after dispersal, bounded above by the age and shortened by a delay of order the dispersal time $\tau$ during the disk phase (Sec.~\ref{sec:evol}). Unbinding a unit mass requires raising $\mathcal{B}$ to zero. A source delivering $q=Lt_w/\Matm$ per unit envelope mass does this if $\mathcal{B}+q>0$, or in units of $c_p\Tdisc$, with $\mathcal{H}=q/(c_p\Tdisc)$,
\begin{equation}
\tilde{\mathcal{B}}+\mathcal{H}>0.
\label{eq:energy}
\end{equation}
The core, with specific heat $c_{\rm core}$ and temperature $T_b$ at the base of the envelope, delivers at most a fraction $\eta\le1$ of its stored heat $\Mcore c_{\rm core}(T_b-\Tdisc)$, so the largest envelope mass fraction it can unbind is
\begin{equation}
X_{\rm res}=\eta\,\frac{c_{\rm core}}{c_p}\,\frac{T_b/\Tdisc-1}{-\tilde{\mathcal{B}}}.
\label{eq:res}
\end{equation}

A Parker wind \citep{P58} starts subsonic near the RCB, passes the sonic point at $R_s=R_B/2$, and escapes, with mass flux
\begin{equation}
\dot M_B=\pi R_B^2c_s\,\rho_{\mathrm{RCB}}\,e^{3/2-R_B/\rrcb},\qquad c_s^2=\mathcal R\Tdisc,
\label{eq:MdotB}
\end{equation}
which is $4\pi R_s^2c_s\rho_s$ with $\rho_s=\rho_{\mathrm{RCB}}e^{3/2-R_B/\rrcb}$ from the isothermal Bernoulli equation, $\tfrac12v^2+c_s^2\ln\rho-GM_p/r=\text{constant}$ \citep{P58}, evaluated between the RCB (where $v\approx0$) and the sonic point. The loss time is $t_B\equiv\Matm/\dot M_B=t_{B0}\,e^{R_B/\rrcb}$, with $t_{B0}=4e^{-3/2}I/(R_B^2c_s)$ and $I=\Matm/(4\pi\rho_{\mathrm{RCB}})$ from Eq.~(\ref{eq:mass}), independent of $\Matm$ at fixed $\rrcb$. Loss finishes within $t_w$ only if $t_B<t_w$:
\begin{equation}
\frac{R_B}{\rrcb}<\Lambda\equiv\ln\frac{t_w}{t_{B0}},
\label{eq:rate}
\end{equation}
which for $r_H\to\infty$ is $\tilde{\mathcal{B}}>1-\nad\Lambda$. Because $\Lambda$ depends only on the logarithm of $t_{B0}$, the choice of radius matters little. In the static figures below (Figs.~\ref{fig:tracks}--\ref{fig:valley}), we evaluate $t_{B0}$ at the radius $r^\ast$ where $t_B(r^\ast)=t_w$. Sec.~\ref{sec:evol} uses $t_{B0}(\rrcb)$.

Gas is lost only if the core's heat can make $\mathcal{B}$ positive and the outflow can empty the envelope within the window:
\begin{equation}
\tilde{\mathcal{B}}+\mathcal{H}>0\quad\text{and}\quad\tilde{\mathcal{B}}>\tilde{\mathcal{B}}^\ast\equiv1-\nad\Lambda.
\label{eq:rule}
\end{equation}
The two lines cross at $\mathcal{H}^\ast=\nad\Lambda-1$, which is $8.66$ for the fiducial planet at $t_w=1$~Gyr. For $\mathcal{H}<\mathcal{H}^\ast$ the energy limit binds, and for $\mathcal{H}>\mathcal{H}^\ast$ the rate limit binds (Fig.~\ref{fig:tracks}). For $t_w=1$~Gyr, the evolutionary paths of Fig.~\ref{fig:tracks} lie far above the energy limit ($\mathcal{H}\gg-\tilde{\mathcal{B}}$) except for the lowest masses and largest envelopes, so the rate limit, here $\tilde{\mathcal{B}}^\ast=-8.66$, sets the outcome for most planets. At dispersal onset a planet with $\tilde{\mathcal{B}}<\tilde{\mathcal{B}}^\ast$ loses no envelope, and one with $\tilde{\mathcal{B}}>\tilde{\mathcal{B}}^\ast$ begins to lose it. The amount lost follows from integrating the energy budget along the contraction path (Sec.~\ref{sec:chain}).

\section{Static Applications of the Criterion}\label{sec:results}
We apply the criterion at a fixed window $t_w$, first to the end of loss, then to the envelope mass, and finally to the radius valley. \citet{MS21} solve $t_B=t_{\rm cool}$, with $t_{\rm cool}$ the envelope cooling time, for the radius at which loss ends. Eq.~(\ref{eq:rate}) with their numerical timescales reproduces their end-of-loss radius over their range of core masses and temperatures ($\Lambda\approx24$--$29$), so $\tilde{\mathcal{B}}^\ast\approx-7$ and $\mathcal{H}^\ast\approx7$ vary slowly across planets.

\begin{figure}
\centering
\includegraphics[width=0.58\textwidth]{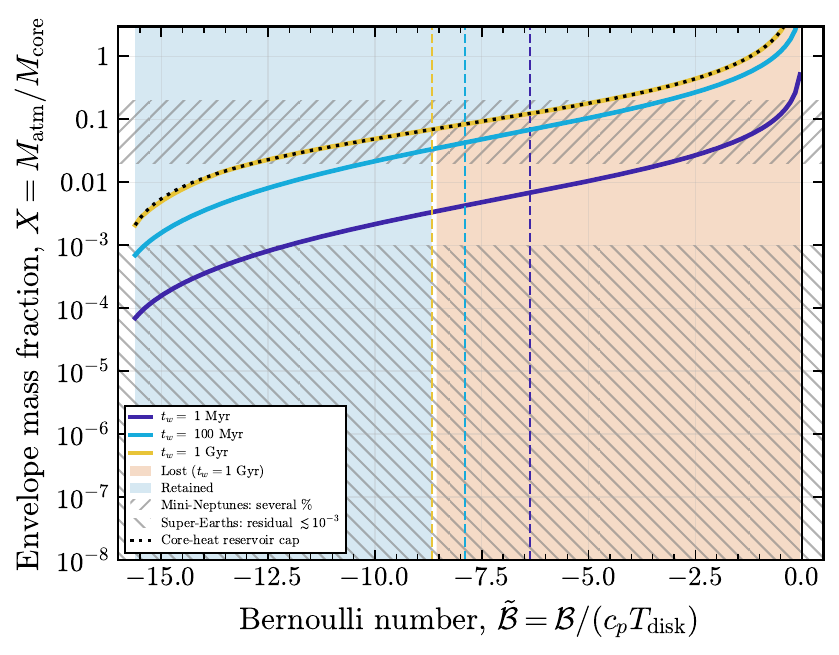}
\caption{Retention map for $\Mcore=5\,M_\oplus$ and $\Tdisc=1000$~K in the envelope mass fraction $X$ and $\tilde{\mathcal{B}}$. Shading is for $t_w=1$~Gyr (orange lost, blue retained). Curves show the energy limit for three windows, the dotted curve the core-heat cap (Eq.~\ref{eq:res}, $\eta=1$), and the dashed lines the rate limits; hatched bands show observed envelope ranges.}
\label{fig:X}
\end{figure}

Figure~\ref{fig:X} shows the criterion in $(\tilde{\mathcal{B}},X)$ for $\Mcore=5\,M_\oplus$ and $\Tdisc=1000$~K, with $\rho_{\mathrm{RCB}}$ and $L$ from Eqs.~(\ref{eq:mass}) and (\ref{eq:L}) and the cap of Eq.~(\ref{eq:res}). At the rate limit, loss requires $X\lesssim7\%$ ($\eta=1$), comparable to the 5\% split between self-regulating and core-dominated envelopes of \citet{GSS18}. Mini-Neptunes (several percent; \citealt{LF14}) lie near or above this bound, and super-Earths with thin residual envelopes \citep{MS21} lie far below it, retained because they have contracted to the left of the rate limit. The threshold rises with core mass and falls with temperature, as do the residual fractions of \citet{MS21}. For long windows the core-heat cap sets it, and for the Myr-scale cooling window of Sec.~\ref{sec:evol} the luminosity limit does.

\begin{figure}
\centering
\includegraphics[width=0.58\textwidth]{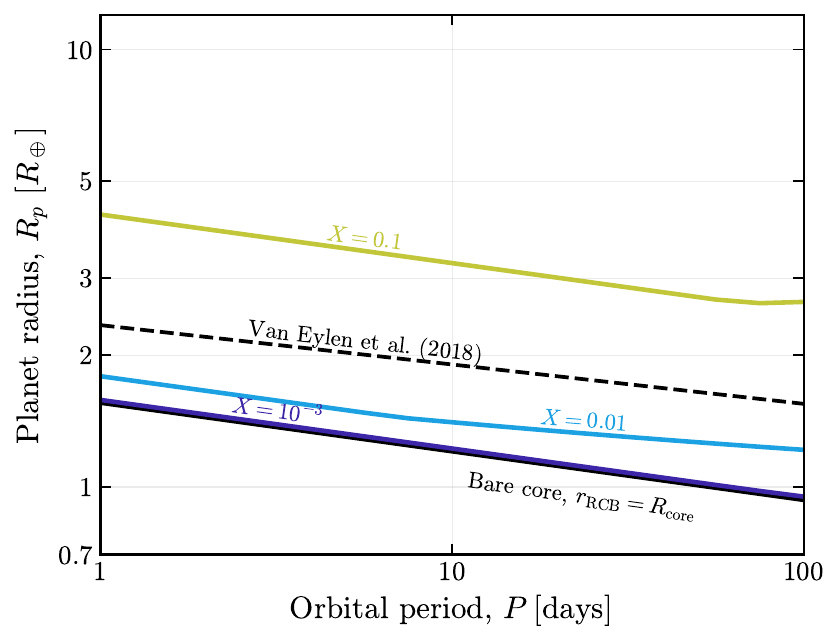}
\caption{Bare-core limit ($r_{\rm RCB}=R_{\rm core}$, black) and edge of retained envelopes with $X=10^{-3}$, $0.01$, and $0.1$ against orbital period for $T_{\rm disk}=T_{\rm eq}$, $t_w=1$~Gyr, and $R_{\rm core}\propto M_{\rm core}^{1/4}$. Dashed: the valley of \citet{VE18}.}
\label{fig:valley}
\end{figure}

A planet of core mass $\Mcore=m\,M_\oplus$ has $\Rcore=m^{1/4}R_\oplus$ \citep{S07,GS19} and retains gas only if the RCB can sit outside the core at the rate limit, $\rrcb=R_B/\Lambda>\Rcore$. Setting $R_B=\Lambda\,\Rcore$ gives the radius of the largest bare core,
\begin{equation}
R_v=R_\oplus\Big(\frac{\Lambda\,R_\oplus\,\mathcal R\,T}{GM_\oplus}\Big)^{1/3}.
\label{eq:valley}
\end{equation}
We take $T=T_{\rm eq}=278.6\,{\rm K}\,(a/{\rm AU})^{-1/2}$, the equilibrium temperature at semimajor axis $a$ around a Sun-like star, which scales as $P^{-1/3}$ with orbital period $P$. Then $R_v\propto P^{-1/9}$, a slope of $-0.11$ that matches \citet{GS19} because both come from the same rate limit, whereas \citet{VE18} measure $-0.09^{+0.02}_{-0.04}$. Figure~\ref{fig:valley} shows the bare-core limit and the edge of retained envelopes, given by $R_B/\Lambda$ for the lowest-mass planet whose threshold $X^\ast$ reaches each $X$. The curves for $X\lesssim10^{-3}$ have slope $-1/9$; for larger $X$ the core-heat limit $X_{\rm res}$ sets the edge at long periods, and the curves flatten slightly. In the time-dependent model the window is the Myr-scale cooling time of the envelope, which gives a shallower slope (Secs.~\ref{sec:limits} and~\ref{sec:phase}).

\section{Time-Dependent Model: Accretion, Dispersal, and Retention}\label{sec:evol}
We follow the history that leads to the onset of loss, extending the criterion to a planet that accretes from the disk, loses the disk over a time of order $\tau$ with an arbitrary history, and then evolves freely.

\subsection{Disk History}\label{sec:diskhist}
\begin{figure}
\centering
\includegraphics[width=\textwidth]{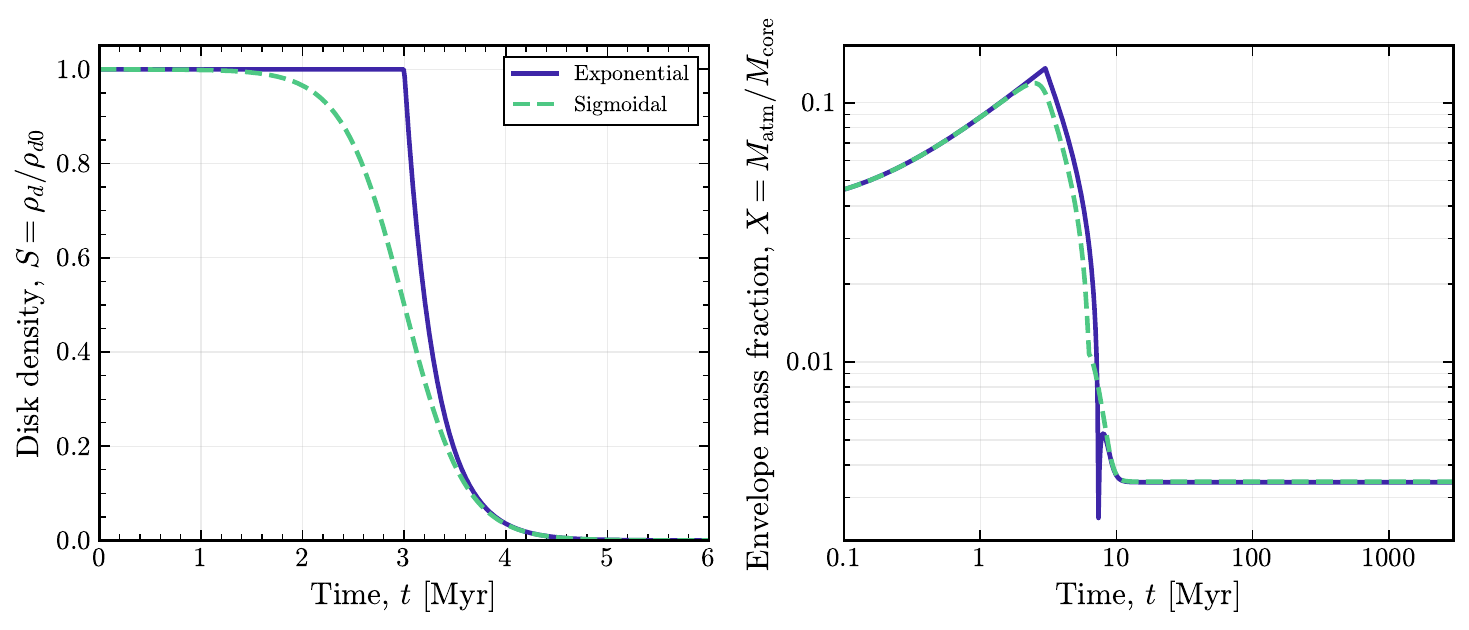}
\caption{Disk density history (left) and envelope mass fraction (right) for exponential and sigmoidal dispersal, for a $5\,M_\oplus$ core at $T_{\rm eq}=1000$~K with $t_d=3$~Myr and $\tau=0.3$~Myr.}
\label{fig:disks}
\end{figure}

The disk enters through its density at the planet, $\rho_d(t)=\rho_{d0}\,S(t)$ with $0\le S\le1$ monotonic. We take the disk to persist until $t_d$ and then decay,
\begin{equation}
S(t)=\begin{cases}1,&t<t_d,\\ \exp[-(t-t_d)/\tau],&t\ge t_d,\end{cases}
\label{eq:S}
\end{equation}
with $t_d=3$~Myr and $\tau=0.3$~Myr in the figures. We fix $\rho_{d0}$ at each temperature by requiring a $5\,M_\oplus$ planet to have $X=0.1$ at $t_d$ when its cooling time equals $t_d$, the cooling-limited accretion condition of \citet{GSS16}. A sigmoidal history, $S=[1+e^{(t-t_d)/\tau}]^{-1}$ (Fig.~\ref{fig:disks}), changes the envelope peak and the final retained fraction only modestly. As the disk disperses, the outflow stays about $10$ times the inflow until about $7.1$~Myr, and the envelope loses mass quickly. It overshoots below the point where outflow equals inflow. Inflow then slightly exceeds outflow, and $X$ climbs back to $5.3\times10^{-3}$. After that it settles toward the final $3.4\times10^{-3}$ while the two rates stay within a few percent of each other. This behavior does not depend on the integrator or its tolerance.

\subsection{Accretion Phase}
While the disk is present, the isothermal layer joins the adiabat at the RCB to the disk density at $R_{\rm out}=\min(R_B,r_H)$ \citep{IH12}, which is $R_B$ for $r_H\to\infty$:
\begin{equation}
\rho_{\mathrm{RCB}}=\rho_d(t)\,\exp\Big[R_B\Big(\frac1{\rrcb}-\frac1{R_{\rm out}}\Big)\Big].
\label{eq:iso}
\end{equation}
With Eq.~(\ref{eq:mass}) this fixes $\Matm$ from $\rrcb$ and $\rho_d$. Inflow and Parker outflow are each of order $t_B^{-1}$, on a timescale far shorter than any other, so only $\rrcb$ evolves. Differentiating the total energy $E=\Matm\varepsilon+C\,T_b$ along the envelope--disk relation of Eq.~(\ref{eq:iso}) (Sec.~\ref{sec:budget} defines $\varepsilon$, the mean energy per unit envelope mass, and $C=\Mcore c_{\rm core}$, the core heat capacity), with $s=\dd\ln\rho_d/\dd t$, gives
\begin{equation}
\frac{\dd\rrcb}{\dd t}=-\,\frac{L+\Matm\,s\,(\varepsilon-\mathcal{B}_{\rm RCB})}{M_{{\rm atm},r}(\varepsilon-\mathcal{B}_{\rm RCB})+\Matm\,\varepsilon'+C\,T_b'},
\label{eq:qs}
\end{equation}
where $M_{{\rm atm},r}=\partial\Matm/\partial r_{\rm RCB}$ at fixed time and primes are derivatives with respect to $\rrcb$ (Eq.~\ref{eq:epsprime}). This is the first law, Eq.~(\ref{eq:first}), applied along this relation, $\dd E/\dd t=-L+\mathcal{B}_{\rm RCB}\,\dd\Matm/\dd t$ with $\dd\Matm/\dd t=M_{{\rm atm},r}\dot r_{\rm RCB}+\Matm s$. Gas crossing the RCB carries $\mathcal{B}_{\rm RCB}$ per unit mass (Sec.~\ref{sec:budget}), and kinetic energy is neglected. The envelope grows while $\rho_d$ is constant because it cools at luminosity $L$ and gas flows in to hold the relation, which is cooling-limited accretion \citep{GSS16,IH12}; $t_{\rm cool}=-\Matm\varepsilon/L$ sets the mass accreted by dispersal. Equation~(\ref{eq:qs}) holds while the envelope tracks the disk, and we continue in Sec.~\ref{sec:budget} from the start of boil-off (Eq.~\ref{eq:transition}).

\subsection{Tracking the Disk During Dispersal}
For a general decay $S(x)$ with $x=(t-t_d)/\tau$, the envelope--disk relation of Eq.~(\ref{eq:iso}) gives $\rho_{\mathrm{RCB}}\propto S$, so $\Matm\propto S$ at fixed $\rrcb$, and following $S$ requires a flux $|\dot M_{\rm atm}|=\Matm|S'|/(\tau S)$. The Parker wind carries at most $\dot M_B$, so tracking holds only while
\begin{equation}
\Big|\frac{\dd\ln S}{\dd(t/\tau)}\Big|<\frac{\tau}{t_B}.
\label{eq:track}
\end{equation}
For an exponential $S$ this is $\tau>t_B$: envelopes with $t_B<\tau$ track the disk and are lost. When Eq.~(\ref{eq:track}) fails, gas leaves at $\dot M_B$ less the inflow $\dot M_{\rm in}$ of Sec.~\ref{sec:model}, with $\dot M_{\rm in}/\dot M_B=S$ at the onset of boil-off, and the mass lost a time $t$ after the onset of dispersal is
\begin{align}
\frac{\Delta\Matm}{\Matm}&\simeq\frac1{t_B}\int_0^{t}\big(1-S\big)\,\dd t'\nonumber\\
&=\frac{1}{t_B}\Big(t-\tau\!\int_0^\infty S\,\dd x\Big),\qquad x=\frac{t'}{\tau},\quad t\gg\tau.
\label{eq:leak}
\end{align}
The disk delays the loss by $\tau\int S\,\dd x$ ($\tau$ for an exponential, $\tau/2$ for a linear ramp), so the window of Eq.~(\ref{eq:rate}) is
\begin{equation}
t_w=t_{\rm post}-\tau\int_0^\infty S\,\dd x,
\label{eq:teff}
\end{equation}
with $t_{\rm post}$ the time available after the onset of dispersal, the cooling time of the envelope or the age. The delay vanishes for $\tau\ll t_{\rm post}$ and follows from the inflow term of Sec.~\ref{sec:model}.

\subsection{Evolution After Dispersal: The Energy Budget}\label{sec:budget}
After dispersal the state is $(\Matm,\rrcb)$. Let $\varepsilon(\rrcb)<0$ be the mean thermal plus gravitational energy per unit mass inside $\rrcb$, so that $E=\Matm\,\varepsilon+C\,T_b(\rrcb)$, with $C=\Mcore c_{\rm core}$ and $C\,T_b$ the core thermal energy. On the adiabat of Eq.~(\ref{eq:adiabat}), with $\theta(x)=1+R_B'(1/x-1/\rrcb)$, $n=1/(\gamma-1)$, and $c_v=c_p/\gamma$,
\begin{align}
\varepsilon(\rrcb)&=\frac{J}{I},\quad I=\int_{\Rcore}^{\rrcb}\!x^2\theta^{\,n}\,\dd x,\quad J=\int_{\Rcore}^{\rrcb}\!x^2\theta^{\,n}\Big(c_v\Tdisc\,\theta-\frac{G\Mcore}{x}\Big)\dd x,\nonumber\\
T_b(\rrcb)&=\Tdisc\Big[1+R_B'\Big(\frac1{\Rcore}-\frac1{\rrcb}\Big)\Big],
\label{eq:eps}
\end{align}
where $I$ is the integral of Eq.~(\ref{eq:mass}) and $T_b$ is the adiabat temperature at the core surface. The derivatives with respect to $\rrcb$, used below, are
\begin{align}
\varepsilon'&=\frac{J'-\varepsilon I'}{I},\qquad T_b'=\frac{R_B'\Tdisc}{\rrcb^2},\nonumber\\
I'&=\rrcb^2+\frac{nR_B'}{\rrcb^2}\int_{\Rcore}^{\rrcb}\!x^2\theta^{\,n-1}\dd x,\nonumber\\
J'&=\rrcb^2\Big(c_v\Tdisc-\frac{G\Mcore}{\rrcb}\Big)+\frac{nR_B'}{\rrcb^2}\int_{\Rcore}^{\rrcb}\!x^2\theta^{\,n-1}\Big(c_p\Tdisc\,\theta-\frac{G\Mcore}{x}\Big)\dd x.
\label{eq:epsprime}
\end{align}
Energy leaves as the luminosity $L$ and as the enthalpy of the escaping gas, which per unit mass is $\mathcal{B}_{\rm RCB}=c_pT_{\rm disk}-GM_{\rm core}/\rrcb$:
\begin{align}
\frac{\dd E}{\dd t}&=-L-\mathcal{B}_{\rm RCB}\,\Big(\!-\frac{\dd\Matm}{\dd t}\Big)\nonumber\\
&=-L-\mathcal{B}_{\rm RCB}\,\dot M_{\rm atm},\nonumber\\
\dot M_{\rm atm}&\equiv-\frac{\dd\Matm}{\dd t}.
\label{eq:first}
\end{align}
Gas reaching infinity needs $\mathcal{E}_\infty-\mathcal{B}_{\rm RCB}$ per unit mass from the exterior, with $\mathcal{E}_\infty\ge0$ the energy per unit mass of the escaped gas, supplied by the luminosity plus any heating $L_{\rm ext}$ absorbed in the outflow, which we keep as an input. With the Parker limit,
\begin{equation}
\dot M_{\rm atm}=\min\!\left(\dot M_B,\ \frac{L+L_{\rm ext}}{\mathcal{E}_\infty-\mathcal{B}_{\rm RCB}}\right),
\label{eq:Mdot}
\end{equation}
and expanding Eq.~(\ref{eq:first}) gives the boundary evolution,
\begin{equation}
\frac{\dd\rrcb}{\dd t}=\frac{-L+\dot M_{\rm atm}\left(\varepsilon-\mathcal{B}_{\rm RCB}\right)}{\Matm\,\varepsilon'(\rrcb)+C\,T_b'(\rrcb)}.
\label{eq:evol}
\end{equation}
The mean $\varepsilon$ enters only through $E$, and the cost of removing mass is evaluated at the RCB, where the gas leaves. The limits in $L_{\rm ext}$ are a planet-powered outflow ($L_{\rm ext}=0$, $\dot M_E=-L/\mathcal{B}_{\rm RCB}$, the energy-limited rate and the criterion of Sec.~\ref{sec:rule}) and a star-heated isothermal wind ($L_{\rm ext}$ large), where only the Parker rate limits the loss \citep{OW16}.

Earlier treatments use a different cost per unit mass. \citet{MS21} evolve $E\to E-L\Delta t$ and cap the loss at $\dot M_L=-L/\varepsilon$, which is $L$ divided by the envelope binding energy per unit mass, with no advected-enthalpy term; \citet{GSS16} and \citet{GS19} use $L/(g\Rcore)$, with $g=GM_{\rm core}/R_{\rm core}^2$ the surface gravity, the binding energy at the core surface. Near the core surface, $-\varepsilon$, $GM_{\rm core}/R_{\rm core}$, and $-\mathcal{B}_{\rm RCB}$ agree to within tens of percent, with order-unity differences at larger radii (Sec.~\ref{sec:limits}).

\subsection{The Complete Model}\label{sec:model}
Eqs.~(\ref{eq:iso}), (\ref{eq:qs}), and (\ref{eq:S}) evolve the state for $t<t_h$, and Eqs.~(\ref{eq:first}), (\ref{eq:Mdot}), and (\ref{eq:evol}) for $t\ge t_h$, where the transition time $t_h$ is defined by
\begin{equation}
t_B\left|\frac{\dd\ln S}{\dd t}\right|=0.1\quad\text{or}\quad\frac{-\Matm\,|\dd\ln S/\dd t|\;\mathcal{B}_{\rm RCB}}{L}=0.5,
\label{eq:transition}
\end{equation}
whichever occurs first (in the runs shown, the second does at the onset of dispersal). The values $0.1$ and $0.5$ set when the disk changes on the timescale of the envelope; halving or doubling both leaves $X_{\rm ret}$ unchanged to four digits in four test cases. Both sets use Eq.~(\ref{eq:mass}) for $\Matm(\rrcb)$, Eq.~(\ref{eq:L}) for $L$, $\mathcal{B}_{\rm RCB}$, the Parker rate of Eq.~(\ref{eq:MdotB}), and, in the second set, the inflow $\dot M_{\rm in}=\pi R_B^2c_s\rho_d(t)e^{3/2-R_B/R_{\rm out}}$ subtracted from $\dot M_{\rm atm}$. This is the Parker flux at the disk density, constructed so that $\dot M_B-\dot M_{\rm in}$ vanishes for the hydrostatic envelope of Eq.~(\ref{eq:iso}) \citep{IH12} and tends to the transonic wind of \citet{OW16} as $\rho_d\to0$. Between these limits, it stands in for the subsonic outflow that \citet{RO24} follow numerically. The inputs are $M_{\rm core}$, $T_{\rm eq}$, $a$, $\rho_{d0}$, $t_d$, and $\tau$.

We use $\gamma=7/5$, mean molecular weight $\mu=2.35$, $\kappa=0.01$~m$^2$~kg$^{-1}$, $R_{\rm core}=R_\oplus(M_{\rm core}/M_\oplus)^{1/4}$, and $C=M_{\rm core}c_{\rm core}$ with $c_{\rm core}=1000$~J~kg$^{-1}$~K$^{-1}$, typical of silicate cores \citep{Alfe02,IS16}. Integration starts at $10^3$~yr with $\rrcb=0.9R_B'$ and a marginally bound envelope; the results are insensitive to the starting time and radius. 

\subsection{Energy-Limited Closed Form and Model Assumptions}
In the energy-limited stage, where $L_{\rm ext}=0$ and $\mathcal{E}_\infty=0$, Eq.~(\ref{eq:Mdot}) gives $\dot M_{\rm atm}=-L/\mathcal{B}_{\rm RCB}$ and Eq.~(\ref{eq:first}) reduces to $\dd E/\dd t=0$, so the state follows from algebra:
\begin{align}
\Matm(\rrcb)&=\frac{E_0-C\,T_b(\rrcb)}{\varepsilon(\rrcb)},\nonumber\\
E_0&=M_{\rm atm,0}\varepsilon_0+C\,T_{b,0}.
\label{eq:Econst}
\end{align}
This stage ends at the radius $r_\times$ where $-\dot M_B\mathcal{B}_{\rm RCB}=L$ along Eq.~(\ref{eq:Econst}); it agrees with the full integration to a few percent. The Parker-limited stages are handled by the sequence of Sec.~\ref{sec:chain}.

The model assumes (i) spherical symmetry, so no recycling flow \citep{BR19}; (ii) an ideal gas and constant $\kappa$; (iii) a massless isothermal layer at $T_{\rm disk}$ above the RCB, maintained by stellar irradiation balanced against radiative cooling \citep{TFM24}, so that it does not enter the interior energy budget; (iv) the Parker rate with the isothermal factor $e^{3/2}$, from the Bernoulli equation between the base and $r_s=R_B/2$; (v) $\mathcal{E}_\infty=0$ and $L_{\rm ext}=0$ after dispersal, with the disk entering through the inflow term; (vi) no Hill term in the Bernoulli number of Secs.~\ref{sec:evol}--\ref{sec:phasesec} and a sonic radius of $R_B/2$ (Sec.~\ref{sec:rule} and Appendix~\ref{app:hill} give the size of these effects); and (vii) negligible envelope self-gravity in $\varepsilon$, an error in $g$ of order $X$.

\subsection{The Analytic Retention Calculation}\label{sec:chain}
The criterion of Sec.~\ref{sec:rule} compares limits at one state. As a planet loses mass it contracts, $-\tilde{\mathcal{B}}$ grows, and both the cost of the next unit of mass and the time to remove it change. We follow that path with the equations of Sec.~\ref{sec:budget} and reduce it to a sequence of limits, laid out step by step in Algorithm~\ref{alg:chain}. The paragraphs below derive each step.

The maps below in $(\tilde{\mathcal{B}},X)$ are the regime map of Fig.~\ref{fig:tracks} at fixed core mass and window. With $\rho_{\rm RCB}=\Matm/(4\pi I)$ from Eq.~(\ref{eq:mass}), Eq.~(\ref{eq:L}) gives $L=\ell/\Matm$ with $\ell(\rrcb)=256\pi^2\sigma\Tdisc^4R_B'I(\rrcb)/(3\kappa)$, so the heating parameter is
\begin{align}
\mathcal{H}&=\frac{Lt_w}{\Matm c_p\Tdisc}=\frac{\ell(\rrcb)\,t_w}{c_p\Tdisc\,\Mcore^2X^2},\nonumber\\
\rrcb&=\frac{R_B'}{1-\tilde{\mathcal{B}}},
\label{eq:HX}
\end{align}
so a point $(\tilde{\mathcal{B}},X)$ is a point $(\tilde{\mathcal{B}},\mathcal{H})$, and the energy limit $\mathcal{H}=-\tilde{\mathcal{B}}$ is the curve $X_{\rm crit}$ below. In these variables the rate limit ends the integration at $\tilde{\mathcal{B}}(r_f)=\tilde{\mathcal{B}}^\ast$ (Eq.~\ref{eq:rf}). With $\mathcal{H}_B\equiv Lt_B/(\Matm c_p\Tdisc)$, the switch of Eq.~(\ref{eq:switch}) is $\Xi=-\tilde{\mathcal{B}}/\mathcal{H}_B$ ($\tilde{\mathcal{B}}<0$ for bound gas and $\mathcal{H}_B>0$, so $\Xi>0$), and the outflow is energy limited for $\Xi>1$, which at $t_B=t_w$ is the crossing $\mathcal{H}^\ast$ of Fig.~\ref{fig:tracks}. Figures~\ref{fig:retmapH} and~\ref{fig:chainmapH} show the maps on the axes of Fig.~\ref{fig:tracks}.

With $r_H\to\infty$, the state enters only through $\tilde{\mathcal{B}}$ (which fixes $\rrcb$) and $X$ (which fixes $\Matm$):
\begin{align}
\frac{R_B}{\rrcb}&=\frac{1-\tilde{\mathcal{B}}}{\nad},\qquad t_B=t_{B0}(\rrcb)\,e^{(1-\tilde{\mathcal{B}})/\nad},\label{eq:tBB}\\
\mathcal{H}_B&=\mathcal{H}\,\frac{t_B}{t_w},\label{eq:HBB}\\
\Xi&=\frac{-\tilde{\mathcal{B}}}{\mathcal{H}_B}=\frac{-\tilde{\mathcal{B}}\,t_w}{\mathcal{H}\,t_B}.\label{eq:XiB}
\end{align}
The integration runs from $r_0=R_B'/(1-\tilde{\mathcal{B}}_0)$ to the radius $r_f$ at which $t_B(r_f)=t_w$. The contour of Eq.~(\ref{eq:Econtour}) is drawn in the $(\tilde{\mathcal{B}},\mathcal{H})$ plane through Eq.~(\ref{eq:HX}). The structure integral $I(\rrcb)$ of Eq.~(\ref{eq:mass}) has no closed form, so $I$, $\varepsilon$, and $T_b$ are evaluated numerically.

We first eliminate time. With $\dd\Matm/\dd t=-\dot M_{\rm atm}$, Eq.~(\ref{eq:evol}) gives
\begin{align}
\frac{\dd\ln\Matm}{\dd\rrcb}&=-\frac{\dot M_{\rm atm}}{\Matm}\,\frac{D}{-L+\dot M_{\rm atm}\left(\varepsilon-\mathcal{B}_{\rm RCB}\right)},\nonumber\\
D&\equiv\Matm\,\varepsilon'+C\,T_b',
\label{eq:reduced}
\end{align}
with $\dot M_{\rm atm}$ from Eq.~(\ref{eq:Mdot}). During contraction $D>0$ and the denominator is negative, so mass falls as $\rrcb$ decreases. Time has dropped out, and $t_w$ enters only through the end point, since $t_B=t_{B0}(\rrcb)\,e^{R_B/\rrcb}$ grows exponentially as the envelope contracts. We end the integration at the freeze radius
\begin{equation}
t_B(r_f)=t_w,
\label{eq:rf}
\end{equation}
the rate limit of Eq.~(\ref{eq:rate}) as a radius ($r_f=R_{\rm core}$ if $t_B<t_w$ to the core surface). The retained fraction is $\chi\equiv X_{\rm ret}/X_0=\Matm(r_f)/M_{\rm atm,0}$, started from $(\tilde{\mathcal{B}}_0,X_0)$ at the onset of dispersal.

In the energy-limited stage, where $\dot M_{\rm atm}=-L/\mathcal{B}_{\rm RCB}$, the denominator of Eq.~(\ref{eq:reduced}) is $-L\varepsilon/\mathcal{B}_{\rm RCB}$, so $\dd\ln\Matm/\dd\rrcb=-D/(\Matm\varepsilon)$, which is $\dd E/\dd\rrcb=0$ and integrates to Eq.~(\ref{eq:Econst}) with $E_0$ evaluated at $(M_{\rm atm,0},r_0)$, where $\varepsilon_0=\varepsilon(r_0)$ and $T_{b,0}=T_b(r_0)$. Setting $\Matm=\chi\,M_{\rm atm,0}$ at $\rrcb=r_f$, where $\varepsilon_f=\varepsilon(r_f)$, gives the contour of constant retained fraction,
\begin{equation}
X_0(\chi)=\frac{c_{\rm core}\,[T_b(r_0)-T_b(r_f)]}{\chi\varepsilon_f-\varepsilon_0}.
\label{eq:Econtour}
\end{equation}
The largest envelope whose stored energy the luminosity can radiate in $t_w$, $-\Matm\mathcal{B}_{\rm RCB}=Lt_w$, is
\begin{equation}
X_{\rm crit}=\frac{1}{\Mcore}\left(\frac{\ell\,t_w}{-\,c_p\Tdisc\,\tilde{\mathcal{B}}}\right)^{1/2},
\end{equation}
the energy limit of Sec.~\ref{sec:rule}, scaling as $t_w^{1/2}\kappa^{-1/2}$. The core-heat term of Eq.~(\ref{eq:Econst}) sets the cap of Eq.~(\ref{eq:res}).

In the rate-limited stage, where $\dot M_{\rm atm}=\dot M_B=\Matm/t_B$ and $-\dot M_B\mathcal{B}_{\rm RCB}\ll L$, the denominator of Eq.~(\ref{eq:reduced}) is $-L$ and
\begin{equation}
\frac{\dd\ln\Matm}{\dd\rrcb}=\frac{D}{L\,t_B}=\frac{\Matm^2\varepsilon'+\Matm\,C\,T_b'}{\ell\,t_B}.
\label{eq:ratestage}
\end{equation}
Holding $\Matm$ at its value at the start of the stage gives a quadratic in the initial envelope mass,
\begin{align}
\ln\frac{1}{\chi}&=\mathcal{A}X_0^2+\mathcal{K}X_0,\nonumber\\
\mathcal{A}&=\Mcore^2\!\int_{r_f}^{r_0}\!\frac{\varepsilon'}{\ell\,t_B}\,\dd r,\quad
\mathcal{K}=\Mcore\,C\!\int_{r_f}^{r_0}\!\frac{T_b'}{\ell\,t_B}\,\dd r,
\label{eq:Lambda}
\end{align}
with contour $X_0=\left[-\mathcal{K}+\sqrt{\mathcal{K}^2+4\mathcal{A}\ln(1/\chi)}\right]/(2\mathcal{A})$. Because $t_B$ rises as $e^{R_B/r}$, the integrals are dominated by their outer ends and the loss is set by the state at $r_0$. Letting $\Matm$ decay along the path of Eq.~(\ref{eq:ratestage}) turns this stage into a one-dimensional quadrature; Eq.~(\ref{eq:Lambda}) is the fixed-$\Matm$ limit.

The planet moves between these stages according to whether the outflow is energy limited, which holds where $-\dot M_B\mathcal{B}_{\rm RCB}>L$:
\begin{equation}
\Xi\equiv\frac{-\Matm^2\,\mathcal{B}_{\rm RCB}}{\ell\,t_B}>1,
\label{eq:switch}
\end{equation}
and rate limited where $\Xi<1$. Along the path $\Matm$ falls and $t_B$ rises, so an energy-limited start usually becomes rate limited.

\begin{figure}[!t]\small
\refstepcounter{algo}\label{alg:chain}\noindent\textbf{Algorithm~\thealgo.} Analytic retention calculation for a starting state $(\tilde{\mathcal{B}}_0,X_0)$.
\vspace{2pt}\hrule\vspace{2pt}
\begin{algorithmic}[1]
\State Find the freeze radius $r_f$ by solving $t_B(r_f)=t_w$ (Eq.~\ref{eq:rf}); if there is no root, the loss never freezes and $r_f=\Rcore$.
\State Convert the starting state to a radius and mass, $r_0=R_B'/(1-\tilde{\mathcal{B}}_0)$ and $M_{\rm atm,0}=X_0\Mcore$.
\State If the envelope already starts inside the freeze radius, $r_0\le r_f$, the entire atmosphere is retained ($\chi=1$).
\State Construct a sequence of radii $r_0>r_1>\dots>r_K=r_f$, and at each one evaluate $\ell$, $t_B$, $\varepsilon$, $T_b$ (Eq.~\ref{eq:eps}), $\varepsilon'$, $T_b'$ (Eq.~\ref{eq:epsprime}), and $b\equiv-\mathcal{B}_{\rm RCB}$.
\State Set the mass $\Matm=M_{\rm atm,0}$ and the stored energy $E_0=M_{\rm atm,0}\varepsilon_0+C\,T_{b,0}$, and evaluate the switch parameter $\Xi=b_0\Matm^2/(\ell_0t_{B,0})$ (Eq.~\ref{eq:switch}).
\State Step inward through the radii of step 4, $k=1,\dots,K$, updating the mass $\Matm$ at each step according to the limit the planet is in.
\State \emph{Rate limited} ($\Xi<1$): the mass decays by $M_{\rm atm,new}=\Matm\,e^{\mathcal{S}(\bar M_{\rm atm})}$, evaluated at the midpoint mass $\bar M_{\rm atm}=\Matm\,e^{\mathcal{S}(\Matm)/2}$, with the step exponent from Eq.~(\ref{eq:ratestage}) and $\varepsilon'$, $T_b'$ from Eq.~(\ref{eq:epsprime}),
\begin{equation*}
\mathcal{S}(\Matm)=\Matm^2\!\int_{r_{k-1}}^{r_k}\!\frac{\varepsilon'}{\ell\,t_B}\,\dd r+\Matm\!\int_{r_{k-1}}^{r_k}\!\frac{C\,T_b'}{\ell\,t_B}\,\dd r.
\end{equation*}
\State \emph{Energy limited} ($\Xi\ge1$): the stored energy $E_0$ is conserved (Eq.~\ref{eq:Econst}), so the mass is that which conserves $E_0$, but no lower than the mass $M_{\rm atm,\Xi}=\sqrt{\ell_kt_{B,k}/b_k}$ at which $\Xi=1$,
\begin{equation*}
M_{\rm atm,new}=\max\!\big[(E_0-C\,T_{b,k})/\varepsilon_k,\;M_{\rm atm,\Xi}\big].
\end{equation*}
\State Mass is only lost, so cap $M_{\rm atm,new}$ at $\Matm$, and recompute $\Xi=b_kM_{\rm atm,new}^2/(\ell_kt_{B,k})$. If $\Xi$ has crossed unity, or $M_{\rm atm,new}$ has reached $M_{\rm atm,\Xi}$, the planet has changed limit: switch to the other limit and restart it from the present state, resetting $E_0=M_{\rm atm,new}\varepsilon_k+C\,T_{b,k}$.
\State Set $\Matm=M_{\rm atm,new}$ and move to the next radius. At $r_K=r_f$, return the retained fraction $\chi=\Matm/M_{\rm atm,0}$.
\end{algorithmic}
\vspace{2pt}\hrule
\end{figure}

Against Eq.~(\ref{eq:reduced}) integrated on a $110\times100$ grid of $(\tilde{\mathcal{B}}_0,X_0)$ at $1000$~K and $t_w=3$~Gyr, the analytic sequence gives the same outcome ($\chi<0.1$ or not) in more than $99.9\%$ of cells for $1$--$8\,M_\oplus$, every disagreement lying close to the threshold. In cells with $0.03<\chi<0.3$, the analytic $\chi$ differs from that of Eq.~(\ref{eq:reduced}) by at most $10\%$, with a median of $2\%$ or less, for $1$--$8\,M_\oplus$. The energy stage alone or the rate stage alone reaches only about $70$--$90\%$ at $4$--$8\,M_\oplus$, so both are needed. Other temperatures and windows agree equally well.

The energy-limited contour, Eq.~(\ref{eq:Econtour}), reproduces the contours of Fig.~\ref{fig:chainmap} at $1$ and $2\,M_\oplus$ to the grid resolution. At $4$--$8\,M_\oplus$, the fixed-$\Matm$ quadratic of Eq.~(\ref{eq:Lambda}) reproduces the $\chi=0.9$ contour to a few percent but loses accuracy at smaller $\chi$, as $\Matm$ falls along the path, so the $\chi=0.1$ contour uses the quadrature of Eq.~(\ref{eq:ratestage}).

\begin{figure*}
\centering
\includegraphics[width=0.84\textwidth]{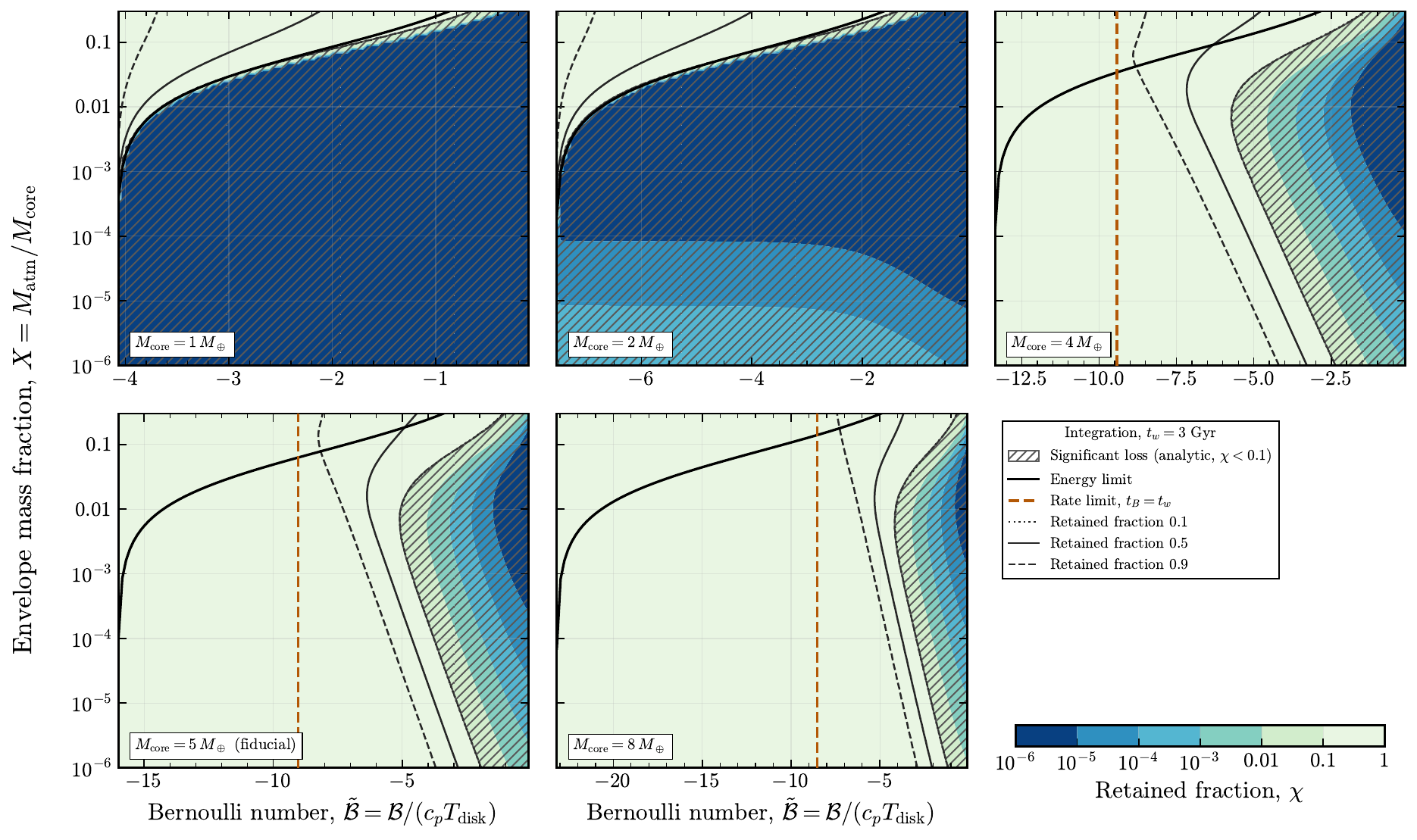}
\caption{Retained fraction at $3$~Gyr against $\tilde{\mathcal{B}}$ and envelope mass fraction at the onset of dispersal, for $M_{\rm core}=1$, $2$, $4$, $5$ (fiducial), and $8\,M_\oplus$ at $T_{\rm disk}=1000$~K. Color and gray contours ($0.1$, $0.5$, $0.9$) come from integrating Eq.~(\ref{eq:reduced}) on a $110\times100$ grid. The solid black curve is the analytic energy limit $X_{\rm min}=\min(X_{\rm crit},X_{\rm res})$, and the dashed orange line the rate limit of Eq.~(\ref{eq:rf}) for $t_w=3$~Gyr (below the core surface at $1$ and $2\,M_\oplus$). Hatching: $\chi<0.1$ from the analytic sequence (Eqs.~\ref{eq:Econst}, \ref{eq:ratestage}, and \ref{eq:switch}), so its edge is the analytic $\chi=0.1$ contour.}
\label{fig:retmap}
\end{figure*}

\begin{figure*}
\centering
\includegraphics[width=0.84\textwidth]{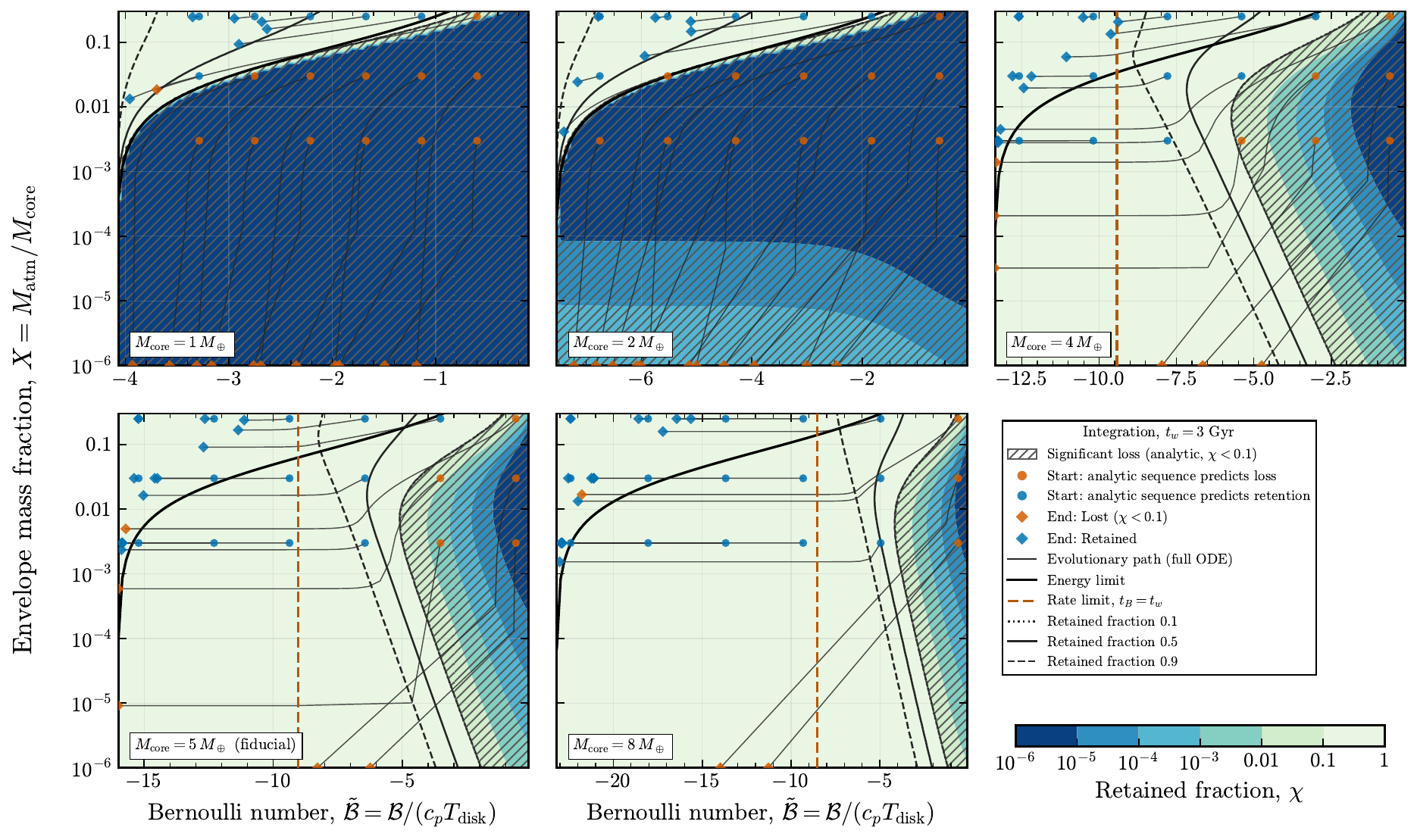}
\caption{As Fig.~\ref{fig:retmap}, with evolutionary paths from the full time-dependent integration for $18$ starting states per core mass. Circles mark the start, colored by the outcome of the analytic sequence (Eqs.~\ref{eq:Econst}, \ref{eq:ratestage}, and \ref{eq:switch}; orange lost, blue retained), and diamonds the end, colored by the simulated outcome ($\chi<0.1$ lost). All starts the sequence predicts lost lie inside the hatched region, none predicted retained do, and the sequence matches the simulated outcome for every evolutionary path. The paths start at the onset of dispersal with instantaneous disk removal.}
\label{fig:chainmap}
\end{figure*}

\begin{figure*}
\centering
\includegraphics[width=0.84\textwidth]{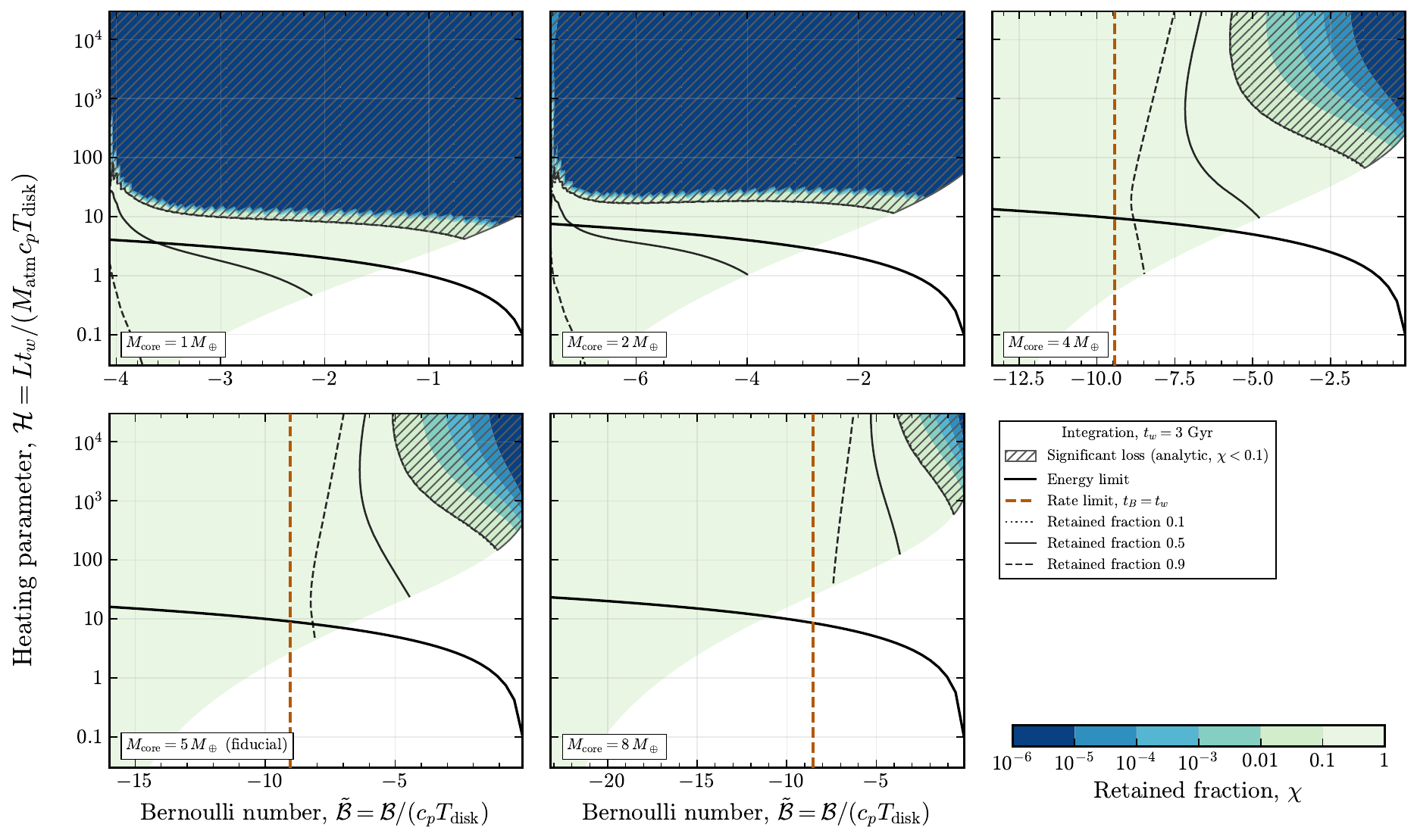}
\caption{As Fig.~\ref{fig:retmap}, with the heating parameter $\mathcal{H}$ of Eq.~(\ref{eq:HX}) for $t_w=3$~Gyr in place of $X$. The solid black line is the energy limit $\mathcal{H}=-\tilde{\mathcal{B}}$ and the dashed orange vertical line the rate limit $\tilde{\mathcal{B}}=\tilde{\mathcal{B}}^\ast$, crossing at $\mathcal{H}^\ast$ as in Fig.~\ref{fig:tracks}. The colors show the retained fraction after integrating along the contraction path to $3$~Gyr, whereas Fig.~\ref{fig:tracks} marks where loss can occur at one instant ($\tilde{\mathcal{B}}+\mathcal{H}>0$ and $\tilde{\mathcal{B}}>\tilde{\mathcal{B}}^\ast$), so the hatched region of significant loss lies inside the region where loss is possible. The white region at low $\mathcal{H}$ is $X>0.3$, beyond the grid.}
\label{fig:retmapH}
\end{figure*}

\begin{figure*}
\centering
\includegraphics[width=0.84\textwidth]{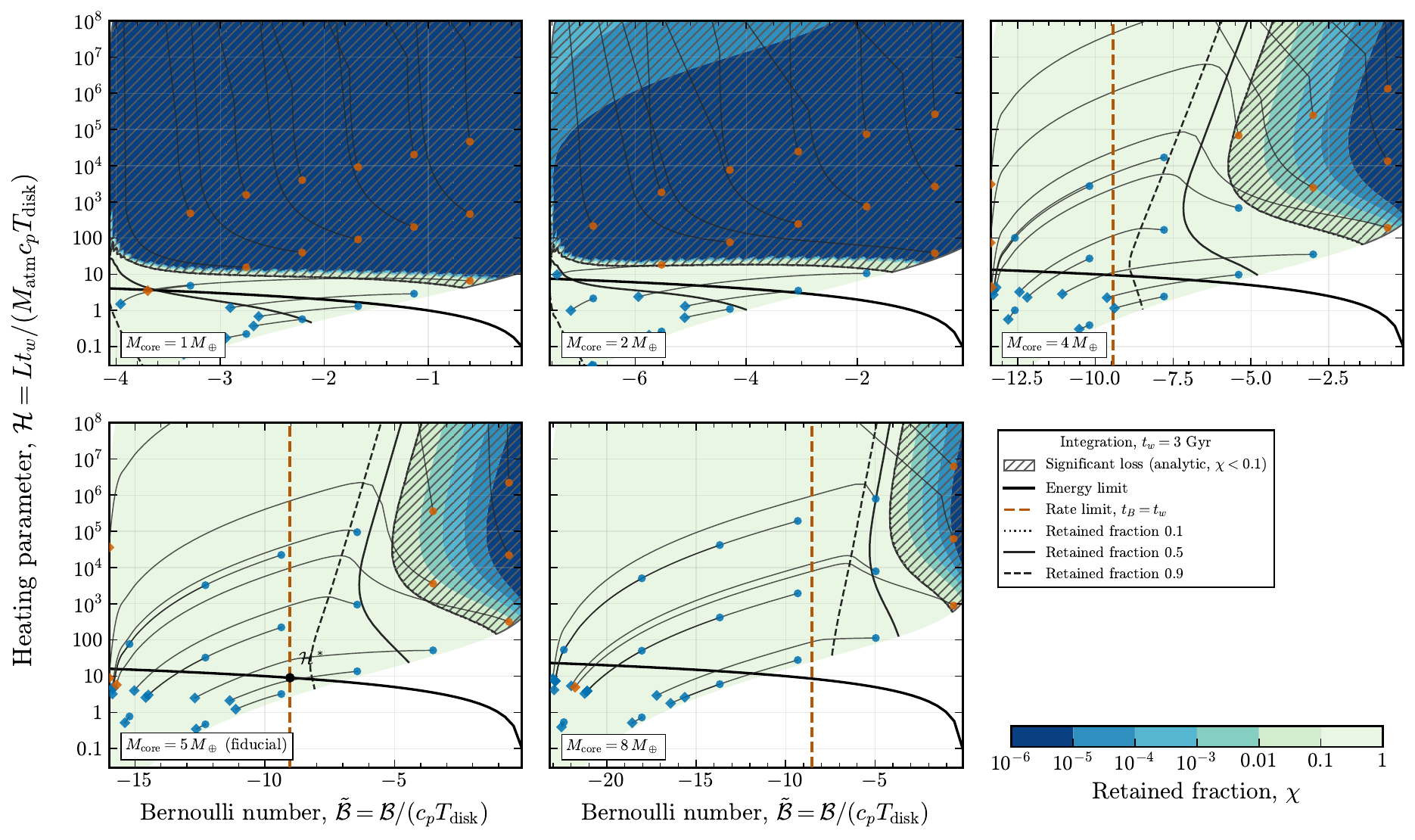}
\caption{As Fig.~\ref{fig:retmapH}, with the evolutionary paths, starts, and ends of Fig.~\ref{fig:chainmap} mapped through Eq.~(\ref{eq:HX}). As a planet contracts, $\tilde{\mathcal{B}}$ falls and the path moves left. Planets that lose their envelope see $\mathcal{H}\propto\Matm^{-2}$ grow and leave through the top. Retained planets end below the energy limit or left of the rate limit, the regions of Fig.~\ref{fig:tracks} where loss ends. $\mathcal{H}^\ast$ marks the crossing of the two limits in the $5\,M_\oplus$ panel.}
\label{fig:chainmapH}
\end{figure*}

\section{Relation to Earlier Limits}\label{sec:limits}
Table~\ref{tab:limits} lists which terms of the model are kept or changed to recover each earlier treatment. The rate and energy limits of Eq.~(\ref{eq:Mdot}) are the Bondi-limited and energy-limited rates of \citet{GS19} and \citet{MS21}, with the Bernoulli number in place of their binding-energy costs.

\begin{table*}[!t]
\centering
\caption{Limits of the unified model. ``Cost'' is the energy per unit mass used to convert the available power into a mass-loss rate, $\dot M_E=(L+L_{\rm ext})/\mathrm{cost}$.}
\label{tab:limits}
\begin{tabular}{lll}
\hline\hline
\parbox[t]{0.31\textwidth}{\raggedright Treatment\strut} & \parbox[t]{0.29\textwidth}{\raggedright Change to Eqs.~(\ref{eq:first})--(\ref{eq:evol})\strut} & \parbox[t]{0.33\textwidth}{\raggedright Result\strut} \\
\hline
\parbox[t]{0.31\textwidth}{\raggedright This work, static\strut} & \parbox[t]{0.29\textwidth}{\raggedright $L_{\rm ext}=0$, $\mathcal{E}_\infty=0$, fixed window $t_w$; cost $-\mathcal{B}_{\rm RCB}$\strut} & \parbox[t]{0.33\textwidth}{\raggedright Sec.~\ref{sec:rule}, Eqs.~(\ref{eq:energy}) and (\ref{eq:rate})\strut} \\[2pt]
\parbox[t]{0.31\textwidth}{\raggedright \citet{MS21}\strut} & \parbox[t]{0.29\textwidth}{\raggedright Cost $-\varepsilon$, no advected-enthalpy term, $E\to E-L\Delta t$\strut} & \parbox[t]{0.33\textwidth}{\raggedright Crossover $t_{\rm cool}=t_{\rm loss}$; agrees with ours when $\varepsilon\approx\mathcal{B}$, i.e.\ $\rrcb\lesssim1.5R_{\rm core}$\strut} \\[2pt]
\parbox[t]{0.31\textwidth}{\raggedright \citet{GSS16} thick phase\strut} & \parbox[t]{0.29\textwidth}{\raggedright Energy-limited stage, $L_{\rm ext}=0$\strut} & \parbox[t]{0.33\textwidth}{\raggedright $\dd E/\dd t=0$: mass is lost at constant stored energy, Eq.~(\ref{eq:Econst})\strut} \\[2pt]
\parbox[t]{0.31\textwidth}{\raggedright \citet{GSS16} thin phase\strut} & \parbox[t]{0.29\textwidth}{\raggedright Core heat against envelope binding energy, $-\Matm\varepsilon\gtrsim C\,\Delta T_b$\strut} & \parbox[t]{0.33\textwidth}{\raggedright $X_{\rm res}\sim3\nabla_{\rm ad}\mu/\mu_c$ ($\mu_c$ the core mean molecular weight), scaling as their $\mu/\mu_c$; the coefficient is $5$--$10\%$ against their $\approx5\%$\strut} \\[2pt]
\parbox[t]{0.31\textwidth}{\raggedright \citet{GS19}\strut} & \parbox[t]{0.29\textwidth}{\raggedright Rate limit $t_B=t_w$\strut} & \parbox[t]{0.33\textwidth}{\raggedright Valley edge $R\propto P^{-1/9}$\strut} \\[2pt]
\parbox[t]{0.31\textwidth}{\raggedright \citet{GS19} Eq.~(4)\strut} & \parbox[t]{0.29\textwidth}{\raggedright Potential energy linearized as $g\Delta R$\strut} & \parbox[t]{0.33\textwidth}{\raggedright Equals the exact $GM_{\rm core}(1/R_{\rm core}-1/r)$ only for $\Delta R\ll R_{\rm core}$; at their start $\Delta R\simeq R_{\rm core}$ it overstates the energy by about $2$\strut} \\[2pt]
\parbox[t]{0.31\textwidth}{\raggedright \citet{GSS16,GS19}, energy cost\strut} & \parbox[t]{0.29\textwidth}{\raggedright Cost $GM_{\rm core}/R_{\rm core}$\strut} & \parbox[t]{0.33\textwidth}{\raggedright Agrees with ours to $R_{\rm core}/R_B'$ as $\rrcb\to R_{\rm core}$, since $-\mathcal{B}(R_{\rm core})=(GM_{\rm core}/R_{\rm core})(1-R_{\rm core}/R_B')$\strut} \\[2pt]
\parbox[t]{0.31\textwidth}{\raggedright \citet{OW16}\strut} & \parbox[t]{0.29\textwidth}{\raggedright $L_{\rm ext}\gg L$; star-heated isothermal wind\strut} & \parbox[t]{0.33\textwidth}{\raggedright Only $\dot M_B$ limits the loss\strut} \\[2pt]
\parbox[t]{0.31\textwidth}{\raggedright \citet{IH12}\strut} & \parbox[t]{0.29\textwidth}{\raggedright Slow dispersal, $\dot M_{\rm out}=\dot M_{\rm in}$\strut} & \parbox[t]{0.33\textwidth}{\raggedright Isothermal hydrostatic envelope that follows $\rho_d(t)$; core heat drives $\rrcb$\strut} \\[2pt]
\parbox[t]{0.31\textwidth}{\raggedright \citet{BR19}\strut} & \parbox[t]{0.29\textwidth}{\raggedright None\strut} & \parbox[t]{0.33\textwidth}{\raggedright Gives the bound test; 3D recycling is outside the model\strut} \\[2pt]
\hline
\end{tabular}
\end{table*}

Eq.~(\ref{eq:rf}) with the RCB at $2R_{\rm core}$ gives a core-mass threshold for loss within $3$~Gyr that scales as $T^{4/3}$ and lies within a few percent of the criterion $M_{\rm core}/M_\oplus\gtrsim6.3\,(T/10^3\,{\rm K})^{4/3}$ of \citet{GSS16} (their Eq.~28), and the valley slope $-1/9$ of \citet{GS19}. With the RCB at the core surface the threshold falls, which is why $1$ and $2\,M_\oplus$ have no rate limit in Fig.~\ref{fig:chainmap}.

\begin{figure}
\centering
\includegraphics[width=0.58\textwidth]{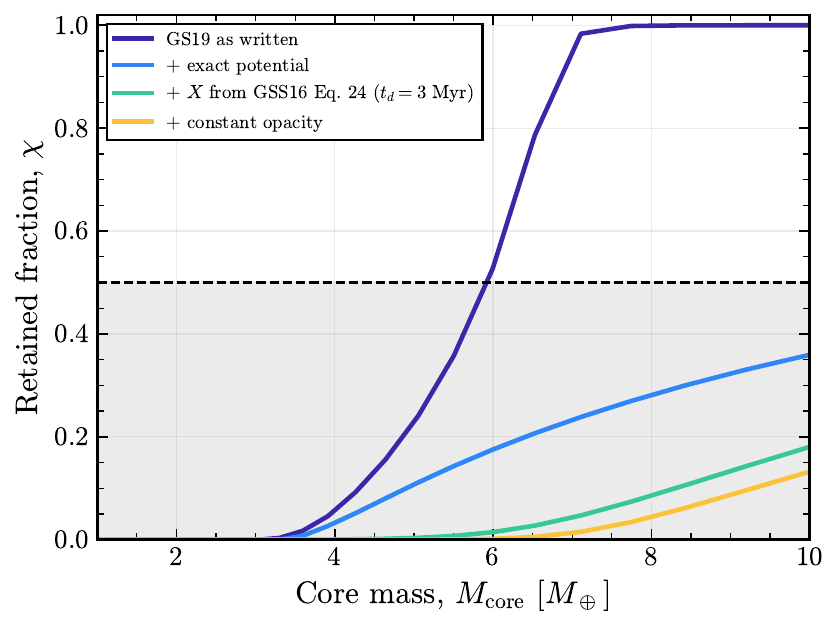}
\caption{Retained fraction $\chi$ at $3$~Gyr against core mass at $P\approx10$~d from Eqs.~(3)--(8) of \citet{GS19}, changing one element at a time (cumulatively): their equations; the exact potential; $X$ from Eq.~(24) of \citet{GSS16}; constant opacity. The dashed line is the $50\%$ retention defining the transition core mass.}
\label{fig:steps}
\end{figure}

\citet{GS19} linearize the potential energy in their Eq.~(4) as $g\Delta R$ with $g=GM_{\rm core}/R_{\rm core}^2$, whereas the exact difference is $GM_{\rm core}(1/R_{\rm core}-1/r)=g\,R_{\rm core}\,\Delta R/(R_{\rm core}+\Delta R)$. The linear form overstates the energy by $1+\Delta R/R_{\rm core}$, a factor of $2$ at their starting $\Delta R\simeq R_{\rm core}$, where the expansion parameter is unity. Integrating their Eqs.~(3)--(8) with our structure, a $50\%$ retention threshold, and $3$~Gyr, one element at a time (Fig.~\ref{fig:steps}), their equations as written give a transition core mass near $6\,M_\oplus$ at $10$~d and a slope near their $-1/9$. The exact potential raises the transition mass and flattens the slope slightly, and replacing their envelope mass fraction $X=0.05(M_{\rm core}/M_\oplus)^{1/2}$ (their Eq.~11) by Eq.~(24) of \citet{GSS16} with $t_d=3$~Myr leaves almost no planet below $10\,M_\oplus$ with half its envelope at $P\le100$~d, since that equation matches the coefficient $0.05$ only for $t_d\approx30$~Myr. The slope is robust to these changes.

The loss-ending criterion of \citet{GS19}, $t_{\rm cool}=t_{\rm loss}$ with $R_B/r_{\rm RCB}$ nearly constant at $r_{\rm RCB}\simeq2R_{\rm core}$ (their Eq.~12), also appears in our integration, where we define the end of loss by $t_B=t_{\rm cool}=-\Matm\varepsilon/L$. At the transition core mass it occurs at $r_{\rm RCB}\approx1.9$--$2.6\,R_{\rm core}$ and $R_B/r_{\rm RCB}\approx24$--$26$ for $P=3$--$100$~d, the static criterion with $t_w=t_{\rm cool}$ and $t_{B0}$ at the RCB. Because $R_B/R_{\rm core}$ at the end of loss rises with period, the transition mass falls more slowly than $R_B\propto T^{-1}$ at fixed $R_B/R_{\rm core}$, which makes our slope shallower than $-1/9$. The transition mass is the same for ages of $1$--$10$~Gyr because loss ends within about $20$~Myr: the envelope mass at $20$~Myr and at $3$~Gyr differ by less than $2\%$, except $6\%$ at $P=3$~d.

\begin{figure}
\centering
\includegraphics[width=0.58\textwidth]{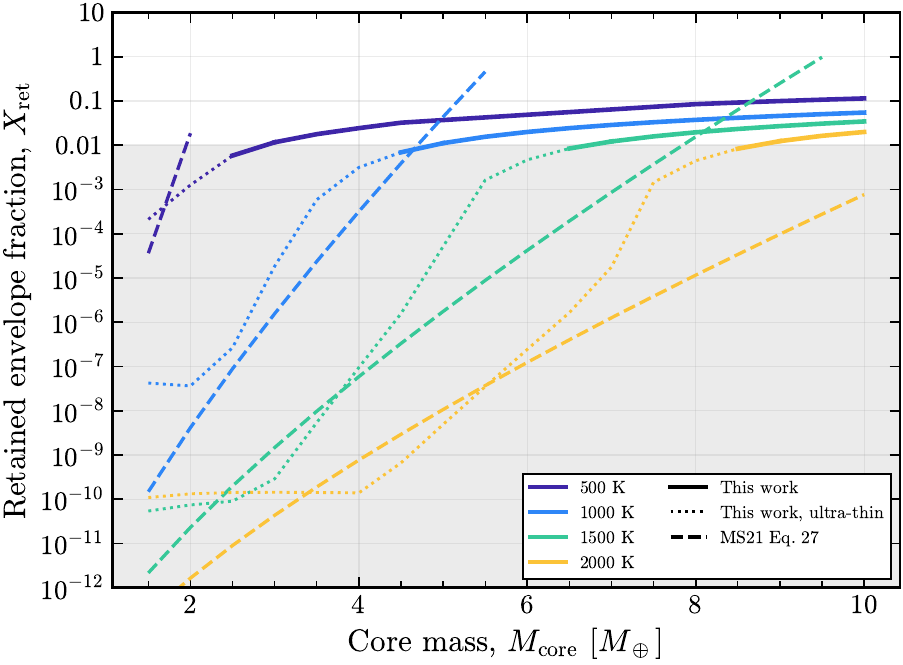}
\caption{Retained envelope fraction $X_{\rm ret}$ against core mass at four equilibrium temperatures. Solid: this work (full history). Dotted: this work where $X<0.01$ (Sec.~\ref{sec:valid}). Dashed: Eq.~(27) of \citet{MS21}.}
\label{fig:ms21}
\end{figure}

Our prefactor $t_{B0}(r)=4e^{-3/2}I(r)/(R_B^2c_s)$ equals Eq.~16 of \citet{MS21},
\begin{equation*}
t_{\rm loss,B}\approx421\,\Big(\frac{M_{\rm core}}{3M_\oplus}\Big)^{5/8}\Big(\frac{T}{10^3\,{\rm K}}\Big)^{-1}\Big(\frac{r}{R_{\rm core}}\Big)^{1/2}e^{R_B/r}~{\rm s},
\end{equation*}
to within tens of percent near $r=5R_{\rm core}$, and differs at other radii because their $r^{1/2}$ is the large-radius form of $I(r)$ for mass concentrated near the core. Their end-of-loss radius (their Eq.~18) and our rate limit agree, with $R_B/r_{\rm RCB}\approx28$ for $t_w$ of order $10$~Myr. Our accreted envelope at dispersal, with $t_{\rm cool}=t_d$, $\kappa=0.01$~m$^2$~kg$^{-1}$, and the RCB at $0.7R_B'$, agrees to within tens of percent with $X\approx0.02\,(M_{\rm core}/M_\oplus)^{0.8}(T/10^3\,{\rm K})^{-0.25}(t/{\rm Myr})^{1/2}$ from their Eq.~(18) for $1$--$8\,M_\oplus$ at $1000$~K. The $t^{1/2}$ follows from $L\propto\Matm^{-1}$ at constant $\kappa$, and the $t^{0.4}$ of \citet{LC15} requires a density-dependent opacity. Figure~\ref{fig:ms21} compares our retained fraction with Eq.~(27) of \citet{MS21} at $r_{\rm RCB}=2R_{\rm core}$, where the two treatments are closest, with the disk density at each temperature fixed as in Sec.~\ref{sec:diskhist}. Both curves rise exponentially with core mass through $e^{R_B/r_{\rm RCB}}$ and reach $X_{\rm ret}=0.01$ at core masses of $1.95$, $4.7$, $7.8$, and $11.3\,M_\oplus$ in \citet{MS21} and $2.9$, $4.9$, $6.7$, and $8.7\,M_\oplus$ here, at $500$, $1000$, $1500$, and $2000$~K, within $4\%$ at $1000$~K and within $50\%$ over the range. The models differ in the starting radius, which \citet{MS21} fix and we integrate, and in the cost per unit mass (Sec.~\ref{sec:budget}).

For the $5\,M_\oplus$, $T_{\rm eq}=900$~K, $0.1$~AU case of Sec.~3.1 of \citet{RO24}, with no core heat, exponential dispersal at $3$~Myr, and their $\Sigma_{g,0}=3\times10^4$~g~cm$^{-2}$ (a midplane density of $4.2\times10^{-4}$~kg~m$^{-3}$ for scale height $c_s/\Omega$), they find final envelope fractions of a few percent for $\tau=10^4$--$10^6$~yr from $30$--$50\%$ at the onset of dispersal, and we find a comparable few percent from $11\%$. Both show a weak dependence on $\tau$ at short dispersal times, a rise at long ones, and a final fraction nearly independent of the initial one. Without the inflow term the rise with $\tau$ disappears, so it follows from the inflow term.

\section{Retained Fraction over Core Mass and Period}\label{sec:phasesec}
\subsection{Retained Fraction}\label{sec:phase}
\begin{figure}
\centering
\includegraphics[width=0.58\textwidth]{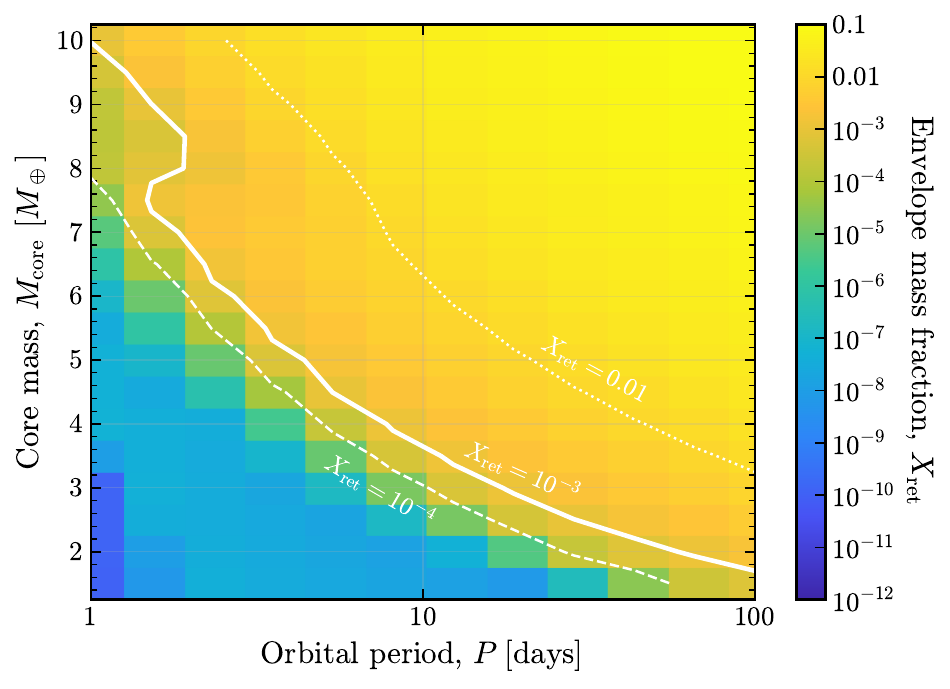}
\caption{Envelope mass fraction $X_{\rm ret}=M_{\rm atm}/M_{\rm core}$ retained at $3$~Gyr from the full history ($t_d=3$~Myr, $\tau=0.3$~Myr). Contours: $X_{\rm ret}=10^{-3}$ (solid), $10^{-4}$ (dashed), and $0.01$ (dotted; Sec.~\ref{sec:valid}).}
\label{fig:phasespace}
\end{figure}

Figure~\ref{fig:phasespace} integrates the full history of Sec.~\ref{sec:evol} on a grid of core mass and period around a solar-mass star ($T_{\rm eq}=278.6\,{\rm K}\,a^{-1/2}$, $a$ in AU), with $\rho_d$ at each period set so that a $5\,M_\oplus$ planet has $X=0.1$ in the cooling-limited state \citep{GSS16} and used at all core masses. The disk is constant to $t_d=3$~Myr and then decays as $e^{-(t-t_d)/\tau}$ with $\tau=0.3$~Myr, and the retained fraction is read at $3$~Gyr, after which it no longer changes. It rises with core mass and period because shorter periods are hotter and $\dot M_B$ depends exponentially on $R_B/\rrcb$. We adopt $X_{\rm ret}=10^{-3}$ as the retention threshold; its contour follows $M_{\rm core}\propto P^{-0.33}$ over $8$--$100$~d (a log--log fit to the transition mass at seven periods), a radius slope of about $-0.08$ for $R_{\rm core}\propto M_{\rm core}^{1/4}$, compared with the $-1/9$ and observed slopes of Sec.~\ref{sec:results}. Thresholds of $10^{-4}$, $10^{-3}$, and $0.01$ give slopes of $-0.10$, $-0.08$, and $-0.07$, and the exponent of $\sim\!0.25$ of \citet{S07} and the envelope's contribution to the observed radius change them only slightly, so the slope stays close to the observed value. The $0.01$ contour lies inside the validity of the model (Sec.~\ref{sec:valid}).

\subsection{Range of Validity and Extensions}\label{sec:valid}
The ideal-gas, constant-$\kappa$ model applies to envelopes with $X\gtrsim0.01$. For thinner envelopes the integration reaches $\Delta R/R_{\rm core}\lesssim0.1$ and RCB pressures of order $10^{4}$~bar, where the equation of state and opacity change. At the end of loss the base temperature of the fiducial planet is about $10^4$~K, where H$_2$ dissociates and the adiabatic index departs from $7/5$; a constant index is also used by \citet{GSS16}, \citet{GS19}, and \citet{MS21}. For the fiducial temperature of $1000$~K ($P=7.9$~d), indices of $1.3$ and $1.25$ move the transition core mass ($X_{\rm ret}=10^{-3}$) from $3.9$ to $4.0$ and $3.4\,M_\oplus$, and change $X_{\rm ret}$ at fixed core mass by factors of up to $4$ and $10$. The end of loss at $r_{\rm RCB}\approx2R_{\rm core}$ follows from the rate criterion, which depends on $\gamma$ only through $\ln t_{B0}$, and the radius slope over $8$--$100$~d is $-0.083$, $-0.096$, and $-0.111$ for $\gamma=1.4$, $1.3$, and $1.25$. Below $X=0.01$ the absolute location of the contours of Fig.~\ref{fig:phasespace} is uncertain, but they still show how the transition core mass varies with period, and we focus on that slope. Extensions to the model include the following: (a) \citet{MSSO25} find that a non-isothermal outflow is better described by $T_{\rm eq}/2^{1/4}$, which raises $R_B$ by about $20\%$ and, through the exponential in $\dot M_B$, lowers the transition mass. (b) \citet{RO24} find that a temperature-dependent opacity changes the temperature trend of the final mass fraction. The equation of state and opacity enter only through $I(r)$, $\varepsilon(r)$, $T_b(r)$, and $L$, so thinner envelopes and a temperature-dependent opacity are handled by replacing those functions, with the energy and rate equations unchanged.

\section{Conclusions}\label{sec:disk}
The Bernoulli number $\mathcal{B}$ determines whether gas is bound, what it costs to remove, and how the outflow is suppressed, so the energy and rate limits are two conditions on $\mathcal{B}$. Published energy limits follow as limits of $-\mathcal{B}$: $-\mathcal{B}\to GM_p/R_{\rm core}$ gives $\dot M_E=L/(gR_{\rm core})$ \citep{GSS18,GS19}, $-\mathcal{B}\to GM_p/R_{\rm out}$ gives the energy cost of \citet{BS19}, and $\mathcal{B}<0$ alone gives \citet{BR19}.

Adding the energy budget of Eq.~(\ref{eq:first}) and an accretion phase gives one analytic time-dependent model, Eqs.~(\ref{eq:iso}), (\ref{eq:qs}), (\ref{eq:S}), (\ref{eq:first})--(\ref{eq:evol}), and (\ref{eq:transition}). It follows a planet from cooling-limited accretion through any dispersal history to late times and contains the limits of earlier work (Table~\ref{tab:limits}). Its treatment of gas returning from the disk reproduces the trends of \citet{RO24}, and the transition in the $(M_{\rm core},P)$ plane has a radius slope close to the observed value \citep{VE18}. The fiducial planet, with $X=0.1$ at $t_d$, leaves dispersal at $\tilde{\mathcal{B}}=-0.67$ and $X=0.14$, and loss ends where $t_B=t_{\rm cool}$, at $\tilde{\mathcal{B}}\approx-6$ (Sec.~\ref{sec:limits}). Temperature-dependent opacity \citep{RO24} and hydrodynamic wind rates \citep{MSSO25} extend the model. Photoevaporation \citep{OS24} can be accommodated by adding the energy supplied to the outflow, $\mathcal{H}_{\rm XUV}$, to $\mathcal{H}$ in Eq.~(\ref{eq:energy}),
\begin{equation}
\mathcal{H}_{\rm XUV}=\frac{\epsilon_{\rm XUV}\,\pi R_{\rm XUV}^2F_{\rm XUV}\,t_w}{\Matm\,c_p\Tdisc},
\label{eq:HXUV}
\end{equation}
with $\epsilon_{\rm XUV}$ the efficiency with which the XUV flux $F_{\rm XUV}$ absorbed at radius $R_{\rm XUV}$ drives the outflow. The same supply, $L_{\rm ext}=\epsilon_{\rm XUV}\pi R_{\rm XUV}^2F_{\rm XUV}$, changes the switch parameter $\Xi$ of Eq.~(\ref{eq:switch}), because the energy available to the outflow becomes $L+L_{\rm ext}$.

\begin{acknowledgments}
During the preparation of this work, the author used Claude in order to search and verify the literature. AI was not used otherwise in the writing of this paper.
\end{acknowledgments}

\appendix
\section{Sensitivity to the Hill Term and the Sonic Radius}\label{app:hill}
The evolutions of Secs.~\ref{sec:evol}--\ref{sec:phasesec} use $R_{\rm out}=\min(R_B,r_H)$ with the semimajor axis $a$ that sets $T_{\rm eq}$, omit the Hill term of Eq.~(\ref{eq:Bt}) in $\mathcal{B}$, and place the Parker sonic radius at $R_B/2$. For $R_B/r_H>2$ the sonic radius lies outside the Hill sphere, so we also test a sonic surface capped at $r_H$ as a bounding test of the Parker geometry, with $\dot M=4\pi r_H^2c_s\rho(r_H)\,e^{-1/2}$ and $\rho(r_H)$ from the hydrostatic profile. We repeat the full time-dependent integration of Sec.~\ref{sec:evol} with the Hill term, the cap, and both, at the disk density of Sec.~\ref{sec:diskhist} for each period. Table~\ref{tab:hill} gives the retained fraction at $3$~Gyr. For $M_{\rm core}\le5\,M_\oplus$ the Hill term changes $X_{\rm ret}$ by $3$--$9\%$, and the cap lowers it by $22\%$ at $P=3.5$~d, $2\%$ at $8.1$~d, and not at all at $28.5$~d, where $R_B/2<r_H$. The ratio depends on the core mass as well as on $R_B/r_H$: the $8\,M_\oplus$ planets, which retain more gas, respond more strongly than the $5\,M_\oplus$ planets at similar $R_B/r_H$, and at $8\,M_\oplus$ and $P=3.5$~d the Hill term raises $X_{\rm ret}$ by a factor of $3$ and the cap lowers it by $37\%$, with both values above the transition. At $P=3.5$~d the transition core mass, defined by $X_{\rm ret}=10^{-3}$ and found by bisection on the full integration, is $5.27\,M_\oplus$ for the model of the main text, $5.26$ with the Hill term, $5.37$ with the cap, and $5.36$ with both. The slope comparison covers $P=8$--$100$~d, where the transition mass follows $M_{\rm core}\propto P^{-0.33}$, a radius slope of $-0.08$ that changes by less than $0.001$ with either change. At $P=12.3$~d and $M_{\rm core}=2.5$, $3$, and $3.5\,M_\oplus$, near the lost regime, the Hill term changes $X_{\rm ret}$ by $0.4$--$0.8\%$. Entries of Table~\ref{tab:hill} below $X\simeq0.01$ lie outside the range of validity of Sec.~\ref{sec:valid}.

\begin{deluxetable}{ccccccc}
\tablecaption{Retained fraction $X_{\rm ret}$ at $3$~Gyr for the model of the main text, with the Hill term in $\mathcal{B}$, with the sonic surface capped at $r_H$, and with both.\label{tab:hill}}
\tablehead{\colhead{$M_{\rm core}$ ($M_\oplus$)} & \colhead{$P$ (d)} & \colhead{$R_B/r_H$} & \colhead{Main text} & \colhead{Hill term} & \colhead{Cap} & \colhead{Both}}
\startdata
$5$ & $3.5$ & $3.7$ & $5.5\times10^{-4}$ & $5.7\times10^{-4}$ & $4.3\times10^{-4}$ & $4.4\times10^{-4}$ \\
$5$ & $8.1$ & $2.8$ & $3.5\times10^{-3}$ & $3.7\times10^{-3}$ & $3.5\times10^{-3}$ & $3.6\times10^{-3}$ \\
$5$ & $28.5$ & $1.9$ & $1.3\times10^{-2}$ & $1.4\times10^{-2}$ & $1.3\times10^{-2}$ & $1.4\times10^{-2}$ \\
$8$ & $12.3$ & $3.4$ & $2.7\times10^{-2}$ & $3.3\times10^{-2}$ & $2.6\times10^{-2}$ & $3.2\times10^{-2}$ \\
$8$ & $3.5$ & $5.1$ & $3.6\times10^{-3}$ & $1.1\times10^{-2}$ & $2.3\times10^{-3}$ & $8.5\times10^{-3}$ \\
\enddata
\end{deluxetable}

\bibliography{refs}
\bibliographystyle{aasjournalv7}
\end{document}